\documentclass[10pt]{article} 
\usepackage{latexsym,amsmath,amssymb}
\usepackage{lscape,enumitem,booktabs}
\usepackage[noend]{algpseudocode}
\usepackage{epstopdf,caption,subcaption,graphicx,xcolor,algorithm,algorithmicx}
\usepackage{tikz,pgfgantt,pgfplots,needspace}
\usepackage{hyperref}
\usepackage[capitalise,noabbrev]{cleveref}
\definecolor{ink}{HTML}{183D59}
\definecolor{accent}{HTML}{136861}
\normalsize
\newtheorem{theorem}{Theorem}
\newtheorem{lemma}{Lemma}
\newtheorem{corollary}{Corollary}

\newtheorem{claim}{Claim}

\newtheorem{observation}{Observation}

\newenvironment{proof}{{\sc Proof. }}{\hfill$\Box$\vspace{0.1in}}
\def\mcA{\mathcal{A}}
\def\mcH{\mathcal{H}}
\title{Asymptotically tight approximability bounds for flow-shop scheduling and a $4/3$ lower bound for open-shop scheduling}
\author{
Jiaxuan~Ma\thanks{School of Mathematics, Hangzhou Dianzi University. Hangzhou, China.
	Emails: \texttt{\{221070019, 2341070105, chenyong, anzhang\} @hdu.edu.cn};
	ORCIDs: \texttt{0009-0006-4819-4002, 0009-0009-5791-398X, 0000-0001-8982-7757, 0000-0002-2622-5158}}
\and
Mengyuan~Hu$^*$
\and
Yong~Chen$^*$\thanks{Corresponding authors.}
\and
Guohui~Lin\thanks{Department of Computing Science, University of Alberta.  Edmonton, Canada.
	Email: \texttt{guohui@ualberta.ca};
	ORCID: \texttt{0000-0003-4283-3396}} $^{\,\dagger}$
\and
An~Zhang$^*$
}
\date{}
\begin{document}
\maketitle

\begin{abstract}
In this paper, we first prove that the best approximation ratio achievable in deterministic polynomial time for
classical flow-shop makespan minimization $F\Vert C_{\max}$ is $\Theta(\log m)$, assuming ${\rm P}\ne{\rm NP}$, where $m$ is the number of machines.
Then, we give a deterministic polynomial-time $O(\log m)$-approximation algorithm.
The algorithm uses vector balancing to control machine loads at each processing-time scale.
For the lower bound, we use the waiting forced by unit operations to convert a gap in the value of a projection game into a gap in makespan.
Moreover, we also obtain tight bounds of $\Theta(h)$ and $\Theta(\log(r+2))$ for more specific parameters $h$ and $r$,
where $h$ counts the distinct processing times and $r$ is the maximum, over jobs, of the number of operations longer than the job's shortest operation.
Finally, for the classical open-shop makespan problem $O\Vert C_{\max}$,
we show that it is NP-hard to distinguish optimal makespans of $6$ and $8$ even when every machine and every job has load $6$.
This settles the $(6,8)$ case of Woeginger's open question and raises the inapproximability bound from $5/4$ to $4/3$ under ${\rm P}\ne{\rm NP}$.

\paragraph{Keywords:}
\mbox{Flow-shop scheduling}; \mbox{open-shop scheduling}; \mbox{makespan minimization}; \mbox{approximation algorithms}; \mbox{hardness of approximation};
\mbox{vector balancing}; \mbox{projection games}
\end{abstract}

\section*{Acknowledgments}
This research is supported by the NNSF of China (Grant Nos. 12471301, 12371316, 92567201),
the PNSF of Zhejiang China (Grant No. LZ25A010001),
the China Scholarship Council (Grant Nos. 202508330173, 202508330175), and
the NSERC of Canada.

\newpage
\section{Introduction}\label{sec01}

In a flow-shop, all jobs visit the machines in the same order.
Mastrolilli and Svensson~\cite[Section~5, question~(3)]{MS11} asked whether requiring every job to be processed on every machine allows a polynomial-time constant-factor approximation.
We show that, unless ${\rm P}={\rm NP}$, the approximation ratio must grow at least logarithmically in the number $m$ of machines, even with positive integer processing times and exactly one non-unit operation per machine.
A deterministic algorithm attains this order of growth.

In an open-shop, each job can choose its own order of visits.
Woeginger~\cite[Open Problem~12]{Woe18} asked for which integers $a < b$ one can efficiently distinguish optimal makespans of at most $a$ from those of at least $b$.
We settle the $(6,8)$ case.

\subsection{The models}

Write $[k]=\{1,\ldots,k\}$.
The machines are indexed by $M=[m]$ and the jobs by $J=[n]$.
All jobs are available at time $0$, and each job has exactly one operation on each machine.
Operation $(i,j)$ has a nonnegative integer processing time $p_{ij}$, a nonnegative real start time $S_{ij}$, and completion time $C_{ij} = S_{ij} + p_{ij}$.
Operations are nonpreemptive.
The processing intervals $[S_{ij},C_{ij})$ of two operations on the same machine or of the same job must be disjoint.
Different machines may process the jobs in different orders.
We minimize the makespan $C_{\max} = \max_{i \in M,\,j \in J} C_{ij}$ and denote the optimum by ${\rm OPT}$.

In a flow-shop, denoted by $F\Vert C_{\max}$, every job visits machines $1,\ldots,m$ in this order, so
\[
 S_{i+1,j} \ge C_{ij} \qquad (1 \le i < m,\ j \in J).
\]
In an open-shop, denoted by $O\Vert C_{\max}$, each job may visit the machines in any order.

\begin{observation}\label{obs01}
In either model, deleting all zero-length operations preserves the optimal makespan.
\end{observation}
\begin{proof}
Deletion preserves feasibility.
In a flow-shop, restore each at the completion time of the last preceding positive-length operation of its job, or at time $0$ if there is none.
In an open-shop, restore all of them at time $0$.
These empty intervals consume no capacity and do not increase the makespan.
\end{proof}

For integer processing times, we count arithmetic operations, comparisons, and indexed array accesses at unit cost.
The hardness results concern deterministic polynomial-time algorithms in the usual sense.

\subsection{Approximation bounds}

Let $m \ge 2$ and $n \ge 1$.
We write $\log$ for the base-$2$ logarithm and $\ln$ for the natural logarithm.
The load bound for both models is
\[
 B = \max\left\{\max_{i \in M}\sum_{j \in J} p_{ij},\
                 \max_{j \in J}\sum_{i \in M} p_{ij}\right\} \le {\rm OPT}.
\]
If $B = 0$, then the optimum is $0$, so we assume $B > 0$.

In the original flow-shop instance let $\lambda_j=\min_i p_{ij}$ and call an operation of job $j$ \emph{long} if its processing time exceeds $\lambda_j$.
Let $h$ count the distinct processing times and $r$ be the largest number of long operations in any job.
Thus
\[
 h=|\{p_{ij}:i\in M,\ j\in J\}|,\qquad
 r=\max_{j\in J}|\{i\in M:p_{ij}>\lambda_j\}|.
\]
We count zero in $h$ if it occurs.

\begin{theorem}[Flow shop approximation]\label{thm01}
There is a deterministic $O(\log m)$-approximation algorithm for $F\Vert C_{\max}$.
It constructs an integral schedule of makespan $O(B\log m)$ using $O((nm)^{4.372})$ elementary operations.
\end{theorem}

\begin{corollary}[Flow shop upper bounds in terms of $h$ and $r$]\label{cor01}
With a minor modification, the deterministic algorithm of Theorem~\ref{thm01} uses $O((nm)^{4.372})$ elementary operations to construct a single integral schedule satisfying
\[
 C_{\max}=O\bigl(B\min\{h,\log(r+2)\}\bigr).
\]
\end{corollary}

\begin{theorem}[Flow shop inapproximability]\label{thm02}
Assume ${\rm P}\ne{\rm NP}$.
There is an absolute constant $c_0>0$ such that every deterministic polynomial-time algorithm for $F\Vert C_{\max}$ has approximation ratio greater than $c_0\log m$ on instances with arbitrarily large $m$.
This holds even when $1\le p_{ij}\le (m^2+1)m+1$ and each machine has exactly one operation of length greater than $1$.
\end{theorem}

\begin{corollary}[Flow shop lower bounds in terms of $h$ and $r$]\label{cor02}
Assume ${\rm P}\ne{\rm NP}$ and restrict $F\Vert C_{\max}$ to the instances in Theorem~\ref{thm02}.
For each $g\in\{h,\log(r+2)\}$ there is an absolute constant $c>0$ such that every deterministic polynomial-time algorithm has approximation ratio greater than $cg$ on instances with arbitrarily large $g$.
\end{corollary}

\begin{theorem}[Open shops]\label{thm03}
For $O\Vert C_{\max}$, it is NP-hard to distinguish ${\rm OPT}=6$ from ${\rm OPT}=8$.
This holds even when $n=m$, $p_{ij}\in\{0,1,2,3,4\}$, and every row and column sums to $6$ and contains at most four nonzero entries.
Consequently, unless ${\rm P}={\rm NP}$, there is no deterministic polynomial-time $\rho$-approximation for any fixed $1\le\rho<4/3$.
\end{theorem}

Table~\ref{tab01} lists the five results and where we prove them.

\begin{table}[htb]
\caption{Approximation bounds for flow-shops and open-shops}\label{tab01}
\centering
\setlength{\tabcolsep}{2pt}
\renewcommand{\arraystretch}{1.24}
\begin{tabular*}{\linewidth}{@{\extracolsep{\fill}}llllc@{}}
\toprule
Result & Model & Type & Ratio & Proof \\
\midrule
Theorem~\ref{thm01} & $F\Vert C_{\max}$ & Upper & $O(\log m)$ & Section~\ref{sec02} \\
Corollary~\ref{cor01} & $F\Vert C_{\max}$ & Upper & $O(h),\ O(\log(r+2))$ & Section~\ref{sec23} \\
\midrule
Theorem~\ref{thm02} & $F\Vert C_{\max}$ & Lower & $\Omega(\log m)$ & Section~\ref{sec22} \\
Corollary~\ref{cor02} & $F\Vert C_{\max}$ & Lower & $\Omega(h),\ \Omega(\log(r+2))$ & Section~\ref{sec23} \\
\midrule
Theorem~\ref{thm03} & $O\Vert C_{\max}$ & Lower & $4/3$ & Section~\ref{sec13} \\
\bottomrule
\end{tabular*}
\par\smallskip
\raggedright
All lower bounds assume ${\rm P}\ne{\rm NP}$.
Both flow-shop lower bounds hold for positive integer processing times with exactly one non-unit operation per machine.
The open-shop lower bound distinguishes optima $6$ and $8$ when $n=m$ and every job and machine has load $6$.
\end{table}

\subsection{Related work}

\paragraph{Approximating flow-shops.}
A flow-shop is an acyclic job shop in which the routes respect a common machine order.
Two lines of work give bounds in terms of different instance parameters.
Feige and Scheideler~\cite{FS98} bounded the makespan in terms of the maximum load $B$.
Czumaj and Scheideler~\cite{CS00} gave a randomized algorithm based on the Lov\'asz local lemma.
As summarized by Mastrolilli and Svensson~\cite[Sections~1.1 and~5]{MS11}, this gives an approximation ratio of $O((\log B)^{1+\delta})$ for every fixed $\delta>0$ and sufficiently large $B$.
Even for a fixed number of machines, $B$ can be arbitrarily large.

Goldberg, Paterson, Srinivasan, and Sweedyk~\cite[Theorem~1.2(a)]{GPS01} gave a deterministic bound for general job shops.
Let $u$ be the maximum number of operations per job and $p_{\max}$ the maximum processing time.
For flow-shops, substituting $u\le m$ and $\min\{mu,p_{\max}\}\le m^2$ into their bound gives an $O((\log m/\log\log m)^2)$ approximation.
Theorem~\ref{thm01} reduces this to $O(\log m)$.
The key is to spend $O(B)$ time on each rounded length while preserving the order of operations across lengths.

\paragraph{Processing times and the parameters $h$ and $r$.}
For bounded $p_{\max}$, the bounds of Goldberg and coauthors~\cite[Theorems~1.2(b) and~1.3(a)]{GPS01} give a deterministic $O(\log m/\log\log m)$ approximation and a randomized constant-factor approximation with high probability.
Bounding $h$ still permits arbitrary ratios between processing times.
Feige and Scheideler~\cite[Theorem~1.1(2)]{FS98} proved an existence bound of $O_h(B)$ for acyclic job shops with a fixed number of distinct processing times.
Corollary~\ref{cor01} gives a deterministic construction with linear dependence on $h$ for flow-shops.

The parameter $r$ measures variation within a job.
For instance, if every job has its own constant processing time, $h$ can be as large as $n$ while $r=0$.
Conversely, one job with a single unit operation and $m-1$ operations of length two has $h=2$ and $r=m-1$.
Section~\ref{sec23} merges runs of shortest operations within each job to obtain both guarantees in one run.
Corollary~\ref{cor02} shows that the dependence on each parameter is optimal up to a constant factor.

\paragraph{Skipping machines and mandatory visits.}
Williamson and coauthors~\cite{WHH97} proved a $5/4$ hardness bound for flow-shops using unit operations and zero-length visits.
See \href{https://pure.tue.nl/ws/files/2365605/427138.pdf\#page=13}{Theorem~8 and Corollary~9 of the technical report}.
The strictly positive case follows by scaling unit operations to length $L$ and replacing zeros by ones.
Serializing the added visits at the boundaries of an integral four-slot schedule gives makespan at most $4L+nm$, whereas the other case requires at least $5L$.
For any fixed ratio below $5/4$, choose $L$ to be a sufficiently large constant multiple of $nm$.

Mastrolilli and Svensson~\cite[Theorems~1.2 and~1.3]{MS11} studied flow-shops in which jobs may skip machines.
They ruled out constant-factor approximations under ${\rm P}\ne{\rm NP}$ and $O((\log B)^{1-\varepsilon})$ approximations under a stronger assumption on zero-error randomized quasi-polynomial time.
Their construction distinguishes a skipped machine from a required short visit that can force a job to wait~\cite[Section~3.2]{MS11}.
Requiring a visit on every machine can therefore change the interaction between jobs.
Theorem~\ref{thm02} exploits precisely these waits to obtain a logarithmic lower bound in $m$ under ${\rm P}\ne{\rm NP}$ with all processing times positive.
To eliminate the sampling table used as advice, we exploit the fact that a bad table has a short, efficiently checkable certificate.
If a deterministic polynomial-time algorithm achieved ratio $c_0\log m$ for sufficiently small $c_0>0$, we could construct a good table one bit at a time (Section~\ref{sec12}).

\paragraph{Short open-shop schedules.}
Williamson and coauthors~\cite{WHH97} reduced monotone not-all-equal $3$-SAT to distinguishing an optimum of $4$ from one of at least $5$.
Their construction encodes a truth value by the order of two operations of length $2$ in four slots.
Woeginger~\cite[Open Problem~12]{Woe18} asked for which fixed integers $a<b$ one can distinguish ${\rm OPT}\le a$ from ${\rm OPT}\ge b$, singling out $(6,8)$ as one of the first open cases.
Theorem~\ref{thm03} settles this case even with exact optima $6$ and $8$.
The difficulty is to recover a consistent assignment even when a schedule has a seventh slot.

\section{An $O(\log m)$ upper bound for flow-shops}\label{sec02}

To prove Theorem~\ref{thm01}, we round the processing times to $O(\log m)$ lengths and allow $O(B)$ time for each length.
Scheduling the length classes one at a time could reverse the order of two operations of the same job.
We therefore give each operation an integer position and use these positions to interleave batches from different classes.

Feige and Scheideler~\cite{FS98} and Czumaj and Scheideler~\cite{CS00} used delays to schedule parts of a job at different scales.
We shift blocks of consecutive operations, using vector balancing to control the loads on all machines at once.
An operation receives its batch label when the scale of the shift equals its nominal length.

\subsection{Algorithm}

\paragraph{Step 1. Round the processing times.}
By Observation~\ref{obs01}, we may temporarily discard all zero-length operations and set aside jobs of total length zero.
Write $J_j$ and $M_i$ for the sets of remaining operations of job $j$ and machine $i$, respectively.
Use $\Delta_m = B/m$ as the unit of time and let $D_m$ be the smallest power of two at least $m$.
For each operation $o = (i,j)$, round $p_{ij}/\Delta_m$ up to a nominal length $\hat p_o$ and retain the ratio $c_o$ of the actual to the rounded processing time.
Thus
\[
 \hat p_o = \min\{2^s : s \in\mathbb Z_{\ge 0},\ p_{ij} \le 2^s \Delta_m\},
 \qquad c_o = \frac {p_{ij}}{\Delta_m \hat p_o}.
\]

\paragraph{Step 2. Partition jobs and reserve gaps.}
Use one round for each $H = D_m,D_m/2,\ldots,1$, fixing the partitions for all rounds in advance.
Within round $H$, set $d_o = \log(H/\hat p_o)$ for each operation with $\hat p_o \le H$ and use the weights $w_d = (3/5)^d$.
Scan each job, repeatedly taking the longest consecutive block $U$ satisfying
\[
 \sum_{o \in U:\,\hat p_o \le H} (d_o + 1)w_{d_o}^2 \le 1 .
\]
Each summand is at most $1$ since $(d + 1)(9/25)^d$ decreases from $1$.
Operations of nominal length greater than $H$ stay in their blocks.
Reserve a gap of length $H$ between consecutive blocks.

\paragraph{Step 3. Choose shifts and assign labels.}
The initial position of operation $o$ is twice the sum of the nominal lengths up to and including $o$ in its job, plus all gaps reserved before $o$ over all rounds.

In round $H$, each block either stays in place or moves $H$ positions to the right.
We choose the blocks to move by balancing the load at their current positions.
A dyadic interval of length $L$ is $[bL,(b+1)L)$, where $b$ is an integer and $L$ a power of two.

Form a matrix with one column per block $U$.
For each operation $o\in U$ on machine $i$ with $\hat p_o \le H$, consider the dyadic intervals of lengths $\hat p_o,2\hat p_o,\ldots,H$ containing its current position.
For each such interval, enter $w_{d_o}c_o$ in column $U$ of the row indexed by the triple consisting of the machine, the nominal length and the interval.
Use only the rows encountered this way and set all other entries to zero.
If there are no rows, leave all blocks in place.
Otherwise apply Li's deterministic vector balancing algorithm~\cite[Theorem~1.1]{Li26} to obtain a sign $\sigma_U\in\{-1,1\}$ for each column.
Shift every positive block by $H$ and leave every negative block in place.

At the end of round $\hat p$, label each operation of nominal length $\hat p$ by its current position rounded down to a multiple $z$ of $\hat p$.
Later rounds still move the operation but leave its label unchanged.

\paragraph{Step 4. Schedule the batches.}
Group all operations with the same pair $(z,\hat p)$ into a batch.
Process batches in lexicographic order of $(z,\hat p)$, finishing each before starting the next.
Within a batch the machines work in parallel, each processing its operations in order of job index.
Finally restore zero-length operations by Observation~\ref{obs01}.

\subsection{Analysis}

\paragraph{Loads after rounding.}
Since $p_{ij} \le B$ for each $o = (i,j)$, we have $1 \le \hat p_o \le D_m < 2m$, giving at most $1+\lceil\log m\rceil$ distinct nominal lengths.
Using $\hat p_o \le 2p_{ij}/\Delta_m + 1$, the limit of $m$ operations per job and the definition of $B$, we obtain
\[
 0<c_o\le 1,\qquad \sum_{o\in J_j}\hat p_o \le 3m,\qquad
 \sum_{o\in M_i}\hat p_o c_o \le m.
\]

\begin{lemma}\label{lem01}
The batch indices assigned by the algorithm increase strictly along each job.
Each batch has a single nominal length $\hat p$, each $\hat p$ gives $O(m/\hat p)$ batches, and in each batch the coefficients on any machine $i$ sum to $O(1)$.
\end{lemma}

\begin{proof}
The weights $w_d=(3/5)^d$ control both the space reserved for shifts and the load in each batch.
The gap bound uses $2^dw_d^2=(18/25)^d$, while the load bound uses $2^{-d}/w_d=(5/6)^d$.

In round $H$, any two consecutive blocks of a job have combined weight greater than one by maximality.
Since each block occurs in at most two such pairs, the gaps cost at most $2H$ times the job's weight in that round.
Summing over rounds and using $H = 2^{d_o}\hat p_o$ bounds the total gap length of a job by
\[
 2\sum_{o\in J_j}\hat p_o\sum_{d\ge0}(d+1)(18/25)^d=O(m).
\]

The distance between consecutive operations of a job can decrease only at a block boundary, and the corresponding gap covers the decrease.
Thus the distance to the later operation $o$ is always at least $2\hat p_o$.
Each position stays within $O(m)$ since the initial position is $O(m)$ and all shifts together add less than $2D_m$.
After round $\hat p$ the remaining shifts total less than $\hat p$, and rounding down loses less than $\hat p$.
Thus the label $z$ of an operation of nominal length $\hat p$ and its final position $t$ satisfy $t - 2\hat p < z \le t$.
The labels therefore increase strictly along each job.
As each label is a multiple of $\hat p$, there are $O(m/\hat p)$ batches of length $\hat p$.

To bound the load, first note that operations in a block use distinct machines.
Each operation with $\hat p_o \le H$ contributes to exactly $d_o+1$ rows.
Since $c_o\le1$, column $U$ has squared norm
\[
 \sum_{o\in U:\,\hat p_o \le H}(d_o+1)w_{d_o}^2 c_o^2\le1
\]
by the block rule.
Li's theorem thus bounds the absolute signed sum in each row by $99$.

\paragraph{Tracking the load across rounds.}
Fix a machine $i$ and a nominal length $\hat p$.
We count only operations $o$ of that length on machine $i$, each with mass $c_o$ and the sign of its block in the current round.
For $H=2D_m,D_m,\ldots,\hat p$, let $\Phi_H$ be the largest mass in any half-open interval of length $H$ with endpoints divisible by $\hat p$, multiplied by $\hat p/H$.
Use the positions after round $H$, with $2D_m$ denoting the initial positions.
Thus $\Phi_{2D_m}\le m/(2D_m)\le 1/2$, and $\Phi_{\hat p}$ is the largest mass of a batch on this machine at the given length.

Fix such an interval $I$ in round $H$ and put $d=\log(H/\hat p)$.
The operations in $I$ after the shift are precisely the negative ones previously in $I$ and the positive ones previously in $I-H$.
Before the shift, either sign accounts for at most half the mass of each interval plus $99(d+1)/w_d$.
Indeed, the maximal dyadic subintervals partition the interval into at most $2(d+1)$ pieces.
Their lengths range from $\hat p$ to $H$, and at most two have each length since their parents must extend past an endpoint.
On each piece the difference between the two masses is at most $99/w_d$ in absolute value by the corresponding row bound, or zero for an omitted row.

The two intervals together form one interval of length $2H$, so their combined mass before the shift is at most $(2H/\hat p)\Phi_{2H}$.
Hence
\[
 \Phi_H\le\Phi_{2H}+\frac{\hat p}H\frac{198(d+1)}{w_d}
 =\Phi_{2H}+198(d+1)(5/6)^d .
\]
Since each $d$ occurs once, summing the convergent series gives $\Phi_{\hat p}=O(1)$ simultaneously for all machines and nominal lengths.
\end{proof}

\begin{proof}[Proof of Theorem~\ref{thm01}]
By Lemma~\ref{lem01}, each job appears at most once per batch and its batch indices increase strictly, so the schedule is feasible.
In a batch of nominal length $\hat p$, the load on each machine equals $\Delta_m \hat p$ times the sum of its coefficients in the batch, so the batch takes $O(\Delta_m \hat p)$ time.
The $O(m/\hat p)$ batches of each length $\hat p$ take $O(\Delta_m m) = O(B)$ time in total.
There are at most $1+\lceil\log m\rceil$ distinct nominal lengths, giving $C_{\max}=O(B\log m)$.
Every batch starts and ends at integral times, and restoring the zero-length operations preserves integrality and makespan.

\paragraph{Running time.}
Let $N_{\rm op} = nm$ and let $v_H$ be the number of columns in round $H$.
Every block after the first in a job and round accounts for a gap of length at least one.
The total gap bound and the $1+\log D_m$ rounds give $\sum_H v_H=O(N_{\rm op})$.
Each operation contributes to $O(\log(2N_{\rm op}))$ rows per round, so there are at most $O(N_{\rm op}\log(2N_{\rm op}))$ rows in a round.
Grouping the triples by pairwise comparisons takes $O(N_{\rm op}^2\log^3(2N_{\rm op}))$ operations over all rounds.
Nominal lengths are found by doubling, and interval endpoints and labels by scanning multiples up to the current position.
These scans, matrix construction, and scheduling together take $O(N_{\rm op}^3)$ elementary operations.

For any fixed attainable matrix multiplication exponent $\omega_{\rm MM}>2$, the algorithm of Li~\cite[Theorem~1.1]{Li26} chooses all signs in
\[
 O\left(\sum_H\bigl(N_{\rm op}\log(2N_{\rm op})v_H+v_H^{\omega_{\rm MM}+2}\log^3(2v_H)\bigr)\right)
 =O\bigl(N_{\rm op}^{\omega_{\rm MM}+2}\log^3(2N_{\rm op})\bigr)
\]
arithmetic operations and comparisons.
Choosing $2 < \omega_{\rm MM} < 2.372$ (see Li~\cite[Section~2]{Li26}) gives the total bound $O(N_{\rm op}^{4.372})$.
\end{proof}

\section{An $\Omega(\log m)$ lower bound for flow-shops}\label{sec22}

Our gap reduction from {\sc SAT} uses a sampling table of poly-logarithmic length.
Section~\ref{sec12} shows how a sufficiently good approximation algorithm would let us find the table by self-reduction and padding.

Given a Boolean formula $\varphi$, {\sc SAT} asks whether some assignment satisfies it.
Let $N$ be the binary length of $\varphi$ and let $P$ be the smallest prime at least $\lceil\log_2 N\rceil$.
By Bertrand's postulate, $P=\Theta(\log N)$, and trial division finds $P$ in time $(\log(2N))^{O(1)}$.
It suffices to consider sufficiently large $N$.
We prove Theorem~\ref{thm02} by constructing a gap of order $P$ on $2^{O(P)}$ machines.

On each selected subline a job spends a total of $V$ time units in excess of the unit processing times.
For any good advice, a satisfying assignment gives a schedule of makespan at most $5P^2V$.
Conversely, a schedule of makespan at most $a_0P^3V$ implies that the formula is satisfiable, for an absolute constant $a_0>0$.
We prove the converse by contraposition.

Sections~\ref{sec03} and~\ref{sec09} turn the formula into linear tests.
Section~\ref{sec10} encodes these tests in the machine order.
A satisfying assignment synchronizes jobs of the same processing-time level, so that they can advance together.
For an unsatisfiable formula, the unit operations limit how many levels can advance in any short window.
Section~\ref{sec11} uses these limits to find a single job that misses its assigned window in every layer.
To keep the machine count exponential in $P$, a single walk chooses both projection edges and inner seeds, and Appendix~\ref{sec14} generates increasing paths from short seeds.

\subsection{Low-degree projection games with local verification circuits}\label{sec03}

We need a projection game with labels and verification circuits small enough for the simultaneous tests on $P$ layers in Section~\ref{sec09}.

A projection game consists of a bipartite multigraph, a label set at each vertex, and a projection from left labels to right labels on each edge.
A labeling satisfies an edge when the projection of its left label equals its right label.
The value of the game is the maximum fraction of edges that a single labeling can satisfy.
We discard isolated vertices and count edges with multiplicity whenever we sample uniformly.

\begin{lemma}\label{lem02}
There is a fixed integer $\zeta\ge1$ with the following property.
Put $T_*=2\lceil P^{1/\zeta}\rceil$ and $L=P^{1/16}$.
There is a deterministic polynomial-time reduction from {\sc SAT} to a projection game of value one for satisfiable formulas and at most $T_*^{-2}$ otherwise.
The maximum degree on either side, the bit length of each label and the description length of each left verification circuit are at most $L$.
A left label is a tuple of right labels, one per incident edge, checked by the local circuit.
Each edge projects to its coordinate.
If no tuple is valid at some left vertex, the reduction may report unsatisfiability directly.
\end{lemma}

\subsubsection{Regular graphs for degree reduction and sampling}\label{sec04}

Let the vertex set be finite and nonempty, and let $d\ge 6$ be even.
Cohen's algorithm~\cite[Lemma~2.4 and Section~3]{Coh16} constructs a bipartite Ramanujan multigraph on two copies of this set as a list of $d/2$ perfect matchings.
Each matching gives a permutation from the left copy to the right.
We use these permutations and their inverses as the $d$ \emph{ports}, computing each inverse by scanning its matching.
The construction takes deterministic time polynomial in the number of vertices and $d$.

If $B_{\rm bip}$ is the bi-adjacency matrix, identifying the two copies gives adjacency matrix $B_{\rm bip}+B_{\rm bip}^{\mathsf T}$.
We retain parallel edges and count each loop twice.
By Fleming, Hopkins, and Yoshida~\cite[Definition~4.1 and the proof of Proposition~4.2]{FHY26}, the symmetric transition matrix has norm at most $2\sqrt{2/d}$ on mean-zero functions under uniform measure.
Every fixed sequence of ports acts by a permutation, so a uniform start gives a uniform endpoint.

For degree reduction we take $d=8T^2$ at scale $T$, giving norm at most $1/T$.
For all walks, including those in Appendix~\ref{sec15}, we take $d=2^{13}$, giving norm at most $1/32$ and using exactly $13$ bits per step.

\subsubsection{Shrinking the local circuits}\label{sec05}

We prove Lemma~\ref{lem02} by starting with one circuit that checks the entire formula.
Each round replaces the current circuits by much smaller ones.
The new proof alphabet and the number of queries to a single proof position can both be large, so we reduce the alphabet and the right degree before the next round.
We follow the composition of Fleming, Hopkins, and Yoshida~\cite[Sections~10.2 and~11.3]{FHY26}, with a direct estimate for the two reductions.

Take the scales $T_*,T_*^8,T_*^{64},\ldots$ up to the first one at least $N$, and process them in reverse order.
A round takes $T$ to $T^{1/8}$.
Write $d_L,d_R$ for the maximum degrees on the two sides, $\Sigma$ for the right alphabet, and $v_{\rm in}$ for the current value.
For an absolute integer $b$ chosen below, bound the description length of each left circuit by $L_T=T^b$ and maintain
\begin{equation}\label{eq01}
 d_L \le L_T,\qquad d_R,|\Sigma| \le T^{24},\qquad v_{\rm in} \le T^{-2}
\end{equation}
with the value bound required only for unsatisfiable formulas.
Every left circuit checks a tuple with one symbol per incident edge.
We allow invalid tuples, which satisfy none of their edges, so a circuit with no accepting input causes no difficulty.
Initially one left vertex checks the formula, with one degree-one right vertex per variable.
Add a dummy input if there are no variables.
The initial value for an unsatisfiable formula is zero.

\paragraph{Composition.}
At each left vertex use the robust decoder of~\cite[Definitions~10.1 and~10.2 and Lemma~10.5]{FHY26} with error $1/T$ and exponent $1/64$.
The lemma requires $L_T^{-\alpha} \le 1/T$ and $|\Sigma| \le L_T^\gamma$ for absolute $\alpha,\gamma > 0$.
Both follow from~\eqref{eq01} for sufficiently large $b$.
For each input coordinate $j$ and uniform seed $\rho$, the decoder queries $q$ proof symbols and applies a local circuit to the answers.
Allowing for the encoding of symbols and gates, both $q$ and the circuit description length are at most $L_T^{1/32}$.
The proof length, seed count and proof alphabet size are $L_T^{O(1)}$ with absolute exponents.
The decoder uses a common proof length, query count, seed set and proof alphabet even when the input arities differ.
Descriptions include terminals and wiring, so padding a description to length $L_T$ leaves the arity unchanged.
The algebraic construction in the proof of the lemma uses the polynomial-time decoder of Dinur and Harsha~\cite[Definition~3.1 and Section~6.1.2]{DH13}.
For each circuit, coordinate and seed, field operations generate the query points, and elimination implements the interpolation and polynomial membership tests in $L_T^{O(1)}$ time.

Make the queried proof positions at each old left vertex $u$ the new right vertices, shared across queries at $u$.
For each old right vertex $y$ and seed $\rho$, make a left vertex $(y,\rho)$.
For every old edge $e = (u,y)$ it supplies a row of $q$ answers to the decoder for coordinate $j(e)$ at $u$ with seed $\rho$.
Join each answer to its proof position, retaining repeated queries as separate edges.
The circuit at $(y,\rho)$ requires all rows to decode to the same symbol in $\Sigma$.
Perfect decoding of every coordinate of an accepting tuple preserves completeness.

We use the recovery argument from the proof of~\cite[Theorem~10.4]{FHY26}.
It works for a single instance even when query positions depend on the circuit.
Fix a composed labeling and fill in unqueried proof positions arbitrarily.
For each $u$, robustness gives a list of at most $2T$ accepting tuples.
Call a row bad for $j,\rho$ if it decodes to a symbol in $\Sigma$ absent from coordinate $j$ of the list.
For independent uniform $j,\rho$, the expected maximum fraction of answers agreeing with the proof over all bad rows is at most $1/T$, with an empty maximum taken as zero.

Choose one uniform seed $\rho$ and label each $y$ by the common symbol at $(y,\rho)$.
Independently label each $u$ by a uniform list entry, filling undefined choices arbitrarily.
For a uniform old edge $e = (u,y)$, use this same $\rho$ and a uniform query occurrence in its row to sample a uniform composed edge.
Conditional on $u$, the coordinate $j(e)$ is uniform, so the probability of sampling a satisfied edge in a bad row is at most $1/T$.
If the sampled edge is satisfied and its row is good, then the independent list choice satisfies $e$ with probability at least $1/(2T)$.
In the unsatisfiable case the composed value $v_{\rm dec}$ therefore satisfies
\begin{equation}\label{eq02}
 v_{\rm dec} \le 1/T + 2Tv_{\rm in} \le 3/T .
\end{equation}

\paragraph{Reducing the alphabet and the right degree.}
Choose a prime $T \le Q < 2T$ by trial division.
Since the proof alphabet has size $T^{O(b)}$, a constant $\chi$ depending only on $b$ suffices to write each symbol as $\chi$ base-$Q$ digits.
Encode the symbol $s$ by the evaluations on $\mathbb F_Q$ of the polynomial $\phi_s$ of degree less than $\chi$ taking these digits as its values at $0,\ldots,\chi-1$.
For large $T$ these points are distinct.

For each composed right vertex $y$, use its incident edges as the vertices of a graph of degree $d_{\rm reg}=8T^2$ from Section~\ref{sec04}.
For each directed step $z\to z'$ of this graph and each $\beta\in\mathbb F_Q$, join the left endpoint of incidence $z$ to a new right vertex $(y,z',\beta)$.
The new edge reads coordinate $\beta$ of the codeword for the symbol on $z$.
For each incidence the left circuit checks that all copies of each coordinate agree and that the resulting word encodes a symbol.
It then checks the decoded tuple.
This preserves completeness.

For an optimal labeling of the new game, sample a uniform right vertex $(y,z',\beta)$ and two independent uniform incident edges.
All right degrees are $d_{\rm reg}$, so the probability that both edges are satisfied is at least the square of the new value $v_{\rm out}$ by Jensen's inequality.
The experiment chooses $y$ proportionally to its composed degree and then $z'$ and $\beta$ uniformly and independently.
For both edges to be satisfied, their left tuples must be valid and their symbols must agree at coordinate $\beta$.
The pair of symbols is independent of $\beta$, so distinct symbols contribute at most $(\chi-1)/Q$ by the polynomial root bound.

For fixed $y$, let $f_s$ indicate the incidences with a valid left tuple projecting to $s$.
By symmetry of the transition matrix $T_y$, the conditional probability of equal valid symbols is
\[
 \sum_s\|T_y f_s\|_2^2
 \le \sum_s(\mathbb E f_s)^2 + T^{-2}\sum_s\|f_s\|_2^2
 \le \max_s\mathbb E f_s + T^{-2}.
\]
Here we split off the constant part of each indicator and use disjointness.
The first term in the last bound is the fraction of edges at $y$ satisfied by the most frequent valid projection, using the decoded left tuples.
Filling any undefined labels arbitrarily, we obtain a composed labeling, so the average of this fraction over $y$ is at most $v_{\rm dec}$.
Thus in the unsatisfiable case, by~\eqref{eq02},
\begin{equation}\label{eq03}
 v_{\rm out}^2 \le v_{\rm dec} + T^{-2} + (\chi-1)/Q = O(1/T).
\end{equation}

It remains to check~\eqref{eq01} at scale $T^{1/8}$.
For large $T$, we have $v_{\rm out}\le T^{-1/4}$ by~\eqref{eq03} and $d_{\rm reg},Q\le T^3=(T^{1/8})^{24}$.
A composed left vertex checks at most $T^{24}$ rows, each with at most $L_T^{1/32}$ answers and a decoder circuit of description length at most $L_T^{1/32}$.
Each answer gives $Qd_{\rm reg}$ new inputs.
The first $\chi$ coordinates give the symbol index in base $Q$.
Conversion to binary, the range check and each remaining evaluation by a fixed linear combination modulo $Q$ cost $(\log L_T)^{O(1)}$ gates each.
Including the wiring, the new left degree and circuit description length are therefore at most
\[
 O\big(T^{24} L_T^{1/32} Qd_{\rm reg}(\log L_T)^{O(1)}\big) \le T^{b/8}.
\]
Indeed, $Qd_{\rm reg}<16T^3$, so it suffices to choose $b$ with $b\alpha \ge 1$, $b\gamma \ge 24$ and $27+b/32 < b/8$.

Each round increases the edge count by a factor of $T^{O(1)}$ and takes $T^{O(1)}$ time per old edge.
The largest scale is at most $N^8$ for large $N$, and the sum of the logarithms of the scales is at most $8/7$ times its logarithm.
Hence the construction takes $N^{O(1)}$ time.
At scale $T_*$ the soundness bound is $T_*^{-2}$ and all local sizes are $T_*^{O(1)}$ with absolute exponents.
Fix $\zeta$ large enough that these sizes are at most $P^{1/16}$.
We can now enumerate the accepting tuples of each circuit in polynomial time.

If any list of valid labels is empty, completeness certifies unsatisfiability.
This proves Lemma~\ref{lem02}.

\subsection{Linear tests for projection games}\label{sec09}

A job will make one choice in each of $P$ layers.
A linear test ties each choice to a projection game, and a short seed specifies the machines on which the job spends more than one unit of time.

Unless Lemma~\ref{lem02} reports unsatisfiability, take $4\zeta$ independent parallel repetitions of its game to obtain $G$.

Edges are uniform with multiplicity and the projections act coordinate-wise.
If the formula is satisfiable, using the same satisfying base labeling in every coordinate satisfies every edge.
Otherwise, by Dinur and Steurer~\cite[Corollary~1.3]{DS14},
\[
\operatorname{val}(G)\le (4/T_*^2)^\zeta
= \lceil P^{1/\zeta}\rceil^{-2\zeta}\le P^{-2}.
\]
For the repetition bound, pad all base labels to a common bit length and reject strings outside the domain of the corresponding vertex.
Replacing such labels by valid ones preserves every satisfied edge before and after repetition.
Since $\zeta$ is fixed and each base label has at most $L$ bits, we can list the graph and the valid labels in $N^{O(1)}$ time.

\begin{lemma}[Increasing paths]\label{lem03}
There is a rational constant $0<c_{\rm p}\le 1$ with the following property for all sufficiently large $P$.
There are $J_0=2^{O(P)}$ positions and a good advice string of length $P^{O(1)}$ depending only on $P$.
Bad strings have certificates of length $P^{O(1)}$ verifiable in $P^{O(1)}$ time.
For any good advice, the common seed set $\Omega$ consists of all bit strings of a fixed length $O(P)$.
For each $s=4^a$ with $a\in[P]$, every $\omega\in\Omega$ specifies a strictly increasing path of length $s$ in $[J_0]$.
All paths can be generated in $2^{O(P)}$ time.

For any such $s$, fix a table $\mcA\subseteq[J_0]\times[sP]$ of available position-slot pairs.
If at least $7/8$ of the seeds allow the successive positions on their paths to use strictly increasing slots in $\mcA$, then $|\mcA|\ge c_{\rm p}J_0s$.
\end{lemma}

\noindent\emph{Proof idea.}
We generate an increasing path by visiting leaves of a random binary tree from left to right.
Before truncation, the left subtree is visited more often but produces fewer positions per visit.
The two subtrees contribute equally in expectation, and each is equally likely to contain the last leaf visited.
We simulate the traversal with an $O(P)$-bit seed.
A greedy reader takes the earliest available slot after its current time.
The two balance conditions let us compare its entry and exit times across subtrees.
An entropy estimate then shows that reading most paths requires $\Omega(s)$ available slots per position on average.
Appendix~\ref{sec14} gives the proof.

In Section~\ref{sec11} we apply the lemma with $s=4^a$ to bound the capacity of a small window.
For each active level $a$, a schedule yields a table that accommodates at least $7/8$ of the seeds.
The excess processing time of one main operation is $V/s$, and we charge this amount once per distinct position-slot pair in the table.
The resulting charge is at least $c_{\rm p}J_0V$ per active level, independently of $a$.
We fix a good advice string until Section~\ref{sec12}.

\paragraph{Sampling by walks.}
On any finite nonempty alphabet take the graph of degree $2^{13}$ from Section~\ref{sec04}.
Enumerate every start and every sequence of $P-1$ ports.
A uniform walk in this list visits a uniform letter at each position.
We need two consequences of the norm bound $1/32$.

\begin{enumerate}
\item If each position prescribes a set of density at least $1/4$, some walk meets every prescription.
Indeed, suppose the letters reachable while meeting the prescriptions so far have density $\alpha\ge 1/8$.
If a fraction $\beta$ is unreachable in the next step, there are no edges between these two sets.
Applying the norm bound to the centered indicators gives $\alpha\beta\le\sqrt{\alpha\beta}/32$.
Thus $\beta\le 1/128$, leaving density at least $1/8$ reachable in the next prescribed set.
\item If the prescribed sets have average density at most $9/10$, a uniform walk meets all of them with probability at most $(19/20)^P$.
For a set $H$ of density $\alpha$, the transition matrix $T_{\rm walk}$ satisfies
\[
 \|T_{\rm walk}(\mathbf 1_H f)\|_2^2
 \le (\mathbb E\,\mathbf 1_H f)^2+2^{-10}\|\mathbf 1_H f\|_2^2
 \le (\alpha+2^{-10})\|f\|_2^2 .
\]
Start with density one, discard the mass outside the current set and take a step, including a harmless step after the last set.
The surviving mass is at most the final $L_2$ norm.
For densities $\alpha_1,\ldots,\alpha_P$, the arithmetic--geometric mean inequality bounds this norm by
$\prod_j\sqrt{\alpha_j+2^{-10}}\le (9/10+2^{-10})^{P/2}<(19/20)^P$.
\end{enumerate}

We next encode the constraints of $G$ by linear tests over $\mathbb F_P$.
Use bounded fan-in gates throughout.
Let $\Sigma$ be the right alphabet of the base game.
Encode its symbols by the integers $0,\ldots,|\Sigma|-1$ in fixed-length binary.
The validity circuit rejects a tuple if any coordinate encodes an integer at least $|\Sigma|$.
There are at most $L$ coordinates of at most $L$ bits each, so these comparisons use $O(L^2)$ gates in total.
Thus at each left vertex the local transcript, consisting of the input, gate values, validity bit and all projection outputs, still has $O(L^2)$ bits.
Over $\mathbb F_P$, equations of degree at most two specify valid computations exactly.
Impose $z^2=z$ on bits, $z=uv$ on AND gates, $z=1-u$ on NOT gates, equality on copies, the prescribed constants, and validity bit one.

A left vertex $x$ of $G$ must be able to report a string common to all neighbors of a right vertex $y$, while exposing its own computation.
For each repetition coordinate, store in $X$ the local transcript of the corresponding base left vertex and one for every other base left vertex sharing a right neighbor with it.
Check only the vertex's own computation.
For a base edge, read the projection along that edge followed by the transcripts of all distinct left neighbors of its right endpoint, in an order fixed at that endpoint.
Parallel edges retain their own projections but share the neighbor list.
Pad the transcripts, the lists and $X$ itself to common lengths, using a coordinate of $X$ fixed to zero for padding the readouts.

Give $X$ a leading coordinate $X_0=1$.
For $e=(x,y)$ let $I_e$ list index zero followed by the readout indices across the repetition coordinates, allowing repetitions.
Each repetition coordinate stores at most $1+L^2$ transcripts and reads at most $L$ of them, so
\[
 |X|=O(\zeta L^4),\qquad t=|I_e|=O(\zeta L^3).
\]
Every $I_e$ reads all of $x$'s own circuit bits.
Using the same satisfying base labeling in every coordinate makes the resulting readout $X_{I_e}=Y_y$ depend only on $y$.

For $u\in\mathbb F_P^t$ the equation $\xi+u^\top X_{I_e}=0$ will determine the outer round offset $\xi$.
To linearize it and the local equations, represent $XX^\top$ and $\xi X$ by a symmetric matrix $H$ with $H_{00}=1$ and a vector $b$.
Let $d$ list the free upper triangular entries of $H$ and the entries of $b$, so its length is $\kappa=O(|X|^2)=O(P^{1/2})$.
Replace each $X_j$ and $X_jX_k$ in the local equations by $H_{0j}$ and $H_{jk}$, respectively.
Multiplying the offset equation by each coordinate of $X$, including $X_0$, gives the linear test
\begin{equation}\label{eq04}
 H_{*,I_e}u=-b .
\end{equation}
For fixed $e,u$ let $W_e$ be the row space of~\eqref{eq04} and the linearized local equations, all written in $(d,1)$.
The accepted set is $A_{e,u}=\{d:(d,1)\perp W_e\}$.

\begin{lemma}\label{lem04}
Suppose $\operatorname{val}(G)\le P^{-2}$.
Call a pair $(i,x)$ of a layer and a left vertex a line.
Assign each line a nonnegative measure $\mu_{i,x}$ of mass at most one on the vectors $d$.
There is a single choice of $y,u$ such that in every layer $i$,
\[
 \mathbb E_{e=(x,y)} \mu_{i,x}(A_{e,u}) \le \frac 3P,
\]
where the expectation is over a uniform incoming edge of $y$, counted with multiplicity.
\end{lemma}
\begin{proof}
Discard vectors violating the linearized local equations.
At $x$ consider column zero of $H$ and the columns for $x$'s own circuit bits.
Their rank, which we call the rank of $d$ at $x$, is independent of the incident edge since every $I_e$ contains these indices.
If their rank is at least two, then~\eqref{eq04} imposes at least two independent conditions on $u$.
Otherwise each such column $j$ equals $H_{0j}$ times column zero.
In particular $H_{0j}^2=H_{jj}=H_{0j}$, and every gate product is correct.
Hence row zero encodes a valid left label, and its readout $H_{0,I_e}$ contains the true projection along $e$.

Draw $y$ from the right marginal of a uniform edge and $u$ uniformly and independently.
In layer $i$, sample a uniform incoming edge $e=(x,y)$ and a vector $d$ with probability $\mu_{i,x}(d)$, allowing a null outcome for missing mass.
For fixed $y,u$, let $Z'_i$ be the probability that the rank is at least two and~\eqref{eq04} holds.
Let $Z_i$ be the probability that the rank is one and the first row holds.
Then $\mathbb E Z'_i\le P^{-2}$ and $\mathbb E[Z_i\mid y]\le P^{-1}$ since every readout starts with one.

To bound $\operatorname{Var}(Z_i\mid y)$, take two independent samples given $y$ and test both with the same $u$.
Distinct rank-one readouts are linearly independent because they start with one, so the corresponding indicators have zero covariance.
Equal readouts contribute at most $1/P$ and imply equal projections.
Let $p_\sigma$ be the probability of a rank-one outcome projecting to $\sigma$ given $y$.
The probability of equal rank-one readouts is at most $\sum_\sigma p_\sigma^2\le\max_\sigma p_\sigma$.
Averaged over $y$, this maximum is at most $\operatorname{val}(G)$.
Indeed, assign each $y$ a maximizing label and sample a vector independently at each $x$ as above, decoding rank-one vectors and using arbitrary valid labels otherwise.
This labeling satisfies at least that fraction of edges in expectation.
Thus $\mathbb E_y\operatorname{Var}(Z_i\mid y)\le\operatorname{val}(G)/P$.

Bounding the largest centered deviation by the Euclidean norm gives
\[
\mathbb E\max_i(Z'_i+Z_i) \le \sum_i\mathbb E Z'_i+\frac 1P+ \left(\sum_i\mathbb E_y\operatorname{Var}(Z_i\mid y)\right)^{1/2}
 \le 2/P + \sqrt{\operatorname{val}(G)} \le 3/P .
\]
This proves the claim since $Z_i+Z_i^\prime$ bounds the accepted mass in layer $i$.
\end{proof}

\subsection{The flow-shop construction and the schedule for satisfiable formulas}\label{sec10}

Order the lines $(i,x)$ lexicographically, using a fixed order on the left vertices.
Within each line order the sublines $(i,x,j,z)$ by $j\in[P]$ and then by $z\in\mathbb F_P^\kappa$ in a fixed order.
A job chooses one line per layer and one subline per inner position on that line.
At each selected subline it specifies a level and a path seed.

Use the walks of Section~\ref{sec09} twice.
An inner seed consists of a vector $\mathbf t_0\in\mathbb F_P^{\kappa+1}$ and an inner walk with letters $(\mathbf t_j,\omega_j)\in\mathbb F_P^{\kappa+1}\times\Omega$.
The common set $\Theta$ of inner seeds retains multiplicities of starts and port sequences.
For every choice of $y,u$, enumerate all outer walks on the alphabet of pairs consisting of an incoming edge of $y$ and an inner seed in $\Theta$.
Each walk creates one job.
Its $i$th letter chooses an edge $e=(x_i,y)$, hence line $(i,x_i)$, together with the inner seed for that line.

For each test $(e,u)$ fix by elimination a linear surjection $R_e:\mathbb F_P^{\kappa+1}\to W_e$.
On the chosen line use the inner seed to set
\begin{equation}\label{eq05}
 (z_j,a_j)=\mathbf t_0+R_e\mathbf t_j .
\end{equation}

The job selects subline $(i,x_i,j,z_j)$, level $a_j$ and seed $\omega_j$.
We represent field elements indexing levels by the integers in $[P]$, with $P$ representing zero.
Since $t=O(P^{3/16})$ and $\kappa=O(P^{1/2})$, the two enumerations give
\[
 |\Theta|\le P^{2(\kappa+1)}|\Omega|2^{O(P)},\qquad
 n\le |E(G)|P^t|\Theta|2^{O(P)}=2^{O(P)}.
\]

For level $a\in[P]$ put $s_a=4^a$.
On each selected subline, use Lemma~\ref{lem03} with the chosen seed and path length $s_a$.
Create one private machine for the job at each visited position, and no other machines.
Within a subline order machines by increasing position, then decreasing level, then job index.
Empty positions still count toward $J_0$ and have no records.
After counting the $m$ machines set
\[
 V=(nm+1)4^P,\qquad q_a=V/s_a.
\]
Every job visits every machine in order, spending $1+q_a$ on its own level-$a$ machines and one unit on every other machine.
Each machine has exactly one non-unit operation, called its main operation.

Each job selects $P^2$ distinct sublines, contributing between $4$ and $4^P$ machines on each.
Every inner seed can occur with any given incoming edge in the first outer letter because every vertex is a possible start.
Fix the first edge and the inner walk and vary only the last coordinate of $\mathbf t_0$.
By~\eqref{eq05} the first subline then takes all $P$ levels.
The job attaining level $P$ contributes $4^P$ machines on this subline alone, so
\[
 \max\{4^P,4nP^2\}\le m\le nP^2 4^P=2^{O(P)} .
\]
Generating all walks and paths, ordering the machines and writing the matrix take $2^{O(P)}=N^{O(1)}$ time.

Suppose now that the formula is satisfiable.
For each left vertex $x$, let $X_x$ be its consistent string from Section~\ref{sec09}.
Thus $(X_x)_{I_e}=Y_y$ on every edge $e=(x,y)$.
We assign only main operations to the $2P-1$ outer rounds of $2P-1$ inner rounds each.

Write $[\cdot]_P$ for the representative in $\{0,\ldots,P-1\}$.
For a job with parameters $y,u$, the main operations in layer $i$ use outer round $i+[\xi]_P$ with $\xi=-u^\top Y_y$.
Jobs using line $(i,x)$ in this round share $\xi$ and hence $d$ given by $H=X_xX_x^\top$ and $b=\xi X_x$.
Thus $(d,1)\perp W_e$ for each of their tests.

At position $j$ use inner round $j+[\langle\mathbf t_0,(d,1)\rangle]_P$.
The outer round increases strictly with $i$.
Within a layer the inner offset is fixed, so the inner round increases strictly with $j$.
By~\eqref{eq05},
\[
 a_j+\langle z_j,d\rangle=\langle\mathbf t_0,(d,1)\rangle .
\]
On a fixed subline in this round, $z_j,d$ and the inner offset are fixed, so the level $a_j$ is unique.

Process rounds in lexicographic order, deferring unit operations as needed.
For each participating job in turn, perform all outstanding unit operations before its first main operation on the selected subline.
All earlier main operations are complete by the round order.

Group these jobs by selected subline and run the groups in parallel.
Different groups use disjoint intervals of machines.
In a group of level $a$, perform $s_a$ batches.
In each batch all jobs of the group run their next main operation simultaneously for $1+q_a$ time units on distinct private machines.
Between consecutive batches, perform the intervening unit operations of this group one at a time.
These operations stay within the same subline.
End the group at its last batch and, after all rounds, perform all remaining unit operations serially.

For each nonempty round, charge the initial unit operations and the duration of a group that finishes last.
Its batches take $s_a(1+q_a)=V+s_a$ time units.
Beyond $V$, charge one unit to a distinct main operation in each batch and one to each intervening unit operation of this group.
No operation is charged twice, even after we include the final unit operations.
Hence the makespan is at most $(2P-1)^2V+nm\le 5P^2V$.

\subsection{An unsatisfiable formula forces long waits}\label{sec11}

If the formula is unsatisfiable, waiting at unit operations forces one job past the end of its assigned window in every layer.

Fix any schedule and set
\[
 J_{\rm win} = \lfloor P/256\rfloor,\qquad
 \Gamma = c_{\rm p}J_{\rm win}V/4,\qquad
 \Delta = J_{\rm win}\Gamma .
\]
For layer $i$ divide its outer window $[(i-1)\Delta,i\Delta)$ into $J_{\rm win}$ small windows of length $\Gamma$.
We say a job traverses a line or subline within a window if it starts on the first machine and finishes on the last within the window, allowing completion at the right endpoint.
A seed passes at a given level on a subline in a small window if some job selecting that subline, level, and seed traverses the subline within the window.
Unused sublines have empty passing sets.
If the fraction of seeds in $\Omega$ that pass is at least $7/8$, call the level active.

\begin{lemma}[Capacity of a small window]\label{lem05}
At most $J_{\rm win}$ levels are active on any subline in a small window.
\end{lemma}
\begin{proof}
Fix a subline and a small window.
Starting at the left endpoint of the window, lay out a grid of step $q_a/2$ for level $a$.
Use the right endpoints of complete grid intervals as slots, numbered in order.
This gives the same $\lfloor 2\Gamma/q_a\rfloor=\lfloor c_{\rm p}J_{\rm win}s_a/2\rfloor\le s_aP$ slots at every position.
Since successive step sizes differ by a factor of four, any two intersecting half-open grid intervals are nested.

At each position, select one full level-$a$ grid interval within the first $q_a$ units of each main operation witnessing a pass at level $a$.
An interval of length $q_a$ always contains such a grid interval.
Assign to the operation the right endpoint $v$ of the maximal selected interval containing its own at this position.
The point $v$ is also a grid point of level $a$.

The job cannot leave this position by time $v$.
If its interval is maximal, its main operation lasts $1+q_a$ and ends after $v$.
Otherwise the larger interval belongs to a main operation on a later machine, since machines at a position are ordered by decreasing level.
The two main operations overlap, so the job must wait until the other operation ends before spending one unit on that machine.
Thus it leaves the position after $v$ in either case.
Consequently the assigned slots increase strictly along each passing path.

For each level, enter the distinct position--slot pairs in a table and charge $q_a$ per pair.
By Lemma~\ref{lem03}, each active level contributes at least $c_{\rm p}J_0s_aq_a=c_{\rm p}J_0V$.
At a given position a maximal interval of length $q/2$ contributes at most one pair per level, of total cost at most $q\sum_{b\ge0}4^{-b}=4q/3$.
Distinct maximal intervals at a position are disjoint, so their total length over all positions is at most $J_0\Gamma$.
The number of active levels is at most $8\Gamma/(3c_{\rm p}V) = 2J_{\rm win}/3 \le J_{\rm win}$.
\end{proof}

We bound how often the inner walk chooses an active level, allowing a separate choice of window at each position.

Fix a line $(i,x)$.
For this estimate only, enlarge the active set on each subline $(j,z)$ in each small window $\ell$ to exactly $J_{\rm win}$ levels, using Lemma~\ref{lem05}.
Write $g_{j\ell}(z,a)$ for its indicator and $f_{j\ell} = g_{j\ell} - J_{\rm win}/P$.
Use uniform measure on $\mathbb F_P^{\kappa+1}$.
For each $d \in \mathbb F_P^\kappa$, consider the space of mean-zero functions of
$L_d(z,a) = a + \langle d,z\rangle$.
These spaces are pairwise orthogonal since any two distinct forms are jointly uniform.
Each has dimension $P-1$ and consists of functions with mean zero over $a$ for every $z$.
Their dimensions sum to $P^\kappa(P-1)$, the dimension of the full space with this property.
Thus each $f_{j\ell}$ is the sum of its orthogonal projections $f_{j\ell}^{(d)}$ onto these spaces.
Give $d$ weight
\[
 \mu_{i,x}(d) = \sum_{j,\ell}\|f_{j\ell}^{(d)}\|_2^2,
 \qquad
 \sum_d \mu_{i,x}(d) = \sum_{j,\ell}\|f_{j\ell}\|_2^2
 \le PJ_{\rm win}\cdot\frac {J_{\rm win}}P = J_{\rm win}^2 .
\]

These weights depend only on the schedule and the line.
Fix $u$ and an edge $e=(x,y)$.
Use $W_e$ and $R_e$ for the test $(e,u)$.
For $w$ uniform on $W_e$, define
\[
 \bar g^e_{j\ell}(\mathbf t_0)=\mathbb E_{w\in W_e}g_{j\ell}(\mathbf t_0+w).
\]
Since $R_e$ is surjective, $R_e\mathbf t_j$ is uniform on $W_e$ for a uniform inner letter.
Thus by~\eqref{eq05}, $\bar g^e_{j\ell}(\mathbf t_0)$ is the probability that this letter chooses a level in the enlarged set.
If $d\in A_{e,u}$, then $L_d$ vanishes on $W_e$, so averaging over $W_e$ preserves $f_{j\ell}^{(d)}$.
Otherwise $L_d(w)$ is uniform and the component averages to zero.
Orthogonality gives
\begin{equation}\label{eq06}
 \mathbb E_{\mathbf t_0}\sum_{j,\ell}\big(\bar g^e_{j\ell}(\mathbf t_0) - J_{\rm win}/P\big)^2
 = \sum_{d\in A_{e,u}}\sum_{j,\ell}\|f_{j\ell}^{(d)}\|_2^2
 = \mu_{i,x}(A_{e,u}).
\end{equation}

Apply Lemma~\ref{lem04} to the measures $\mu_{i,x}/J_{\rm win}^2$ and fix the resulting $y,u$.
In any layer $i$, draw a uniform incoming edge $e = (x,y)$ and an independent uniform $\mathbf t_0$.
Use the active sets of line $(i,x)$ and take the best window separately for each $j$.
By Cauchy--Schwarz and~\eqref{eq06},
\[
 \begin{aligned}
  \mathbb E_{e,\mathbf t_0}\frac1P\sum_j\max_\ell\bar g^e_{j\ell}(\mathbf t_0)
  &\le \frac {J_{\rm win}}P + \left(\frac 1P \mathbb E_{e,\mathbf t_0}
       \sum_{j,\ell}\big(\bar g^e_{j\ell}(\mathbf t_0) - J_{\rm win}/P\big)^2\right)^{1/2}\\
  &= \frac {J_{\rm win}}P + \left(\frac 1P\mathbb E_e\mu_{i,x}(A_{e,u})\right)^{1/2}\\
  &\le (1 + \sqrt 3)\frac {J_{\rm win}}P < \frac 1{32}.
 \end{aligned}
\]
Thus for at least $3/4$ of the pairs $(e,\mathbf t_0)$ the average of these maxima is at most $1/8$.

Fix such a pair.
If a job traverses its selected line in the outer window, the starting windows of its selected sublines form a nondecreasing sequence $\ell_1,\ldots,\ell_P$.
Append $\ell_{P+1} = J_{\rm win}$.
Whenever $\ell_j = \ell_{j+1}$, the subline must be traversed within window $\ell_j$, including at the final position by the outer completion bound.
For a fixed sequence, take as target at each such $j$ the inner graph vertices whose letters give a pass in window $\ell_j$.
Outside the enlarged active set, fewer than $7/8$ of the path seeds pass.
Thus a uniform letter $(\mathbf t_j,\omega_j)$ gives a pass with probability at most $7/8 + \bar g^e_{j\ell_j}(\mathbf t_0)/8$.
At each strict increase use the entire vertex set.
Since there are at most $J_{\rm win}$ strict increases, the average target density is at most
\[
 \frac {J_{\rm win}}P + \frac 78 + \frac1{64} < \frac 9{10}.
\]

The schedule fixes all passing sets before we count walks.
Counting the occurrences of the $J_{\rm win}$ window indices and applying the binomial theorem gives at most
\[
 \binom{P+J_{\rm win}}{J_{\rm win}} \le 256^{J_{\rm win}}(1+1/256)^{P+J_{\rm win}} \le \exp(P/32)
\]
nondecreasing sequences, since $J_{\rm win} \le P/256$ and $\ln 256 < 6$.
By the second walk bound in Section~\ref{sec09} and a union bound, the fraction of inner walks admitting traversal is at most
$\exp(P/32)(19/20)^P \le \exp(-3P/160) < 1/4$ for large $P$.
In every layer at least $(3/4)^2 > 1/4$ of the outer letters therefore preclude traversal within the assigned window.
The first walk bound in Section~\ref{sec09} gives an already enumerated walk meeting all these sets, hence a single job.
Its first selected line starts no earlier than zero and finishes after $\Delta$.
Inductively it starts its selected line in layer $i$ no earlier than $(i-1)\Delta$ and must finish after $i\Delta$.
Thus the makespan exceeds $P\Delta=\Omega(P^3V)$.

\subsection{Eliminating advice and completing the proof}\label{sec12}

\begin{proof}[Proof of Theorem~\ref{thm02}]
The only advice is the sampling table in Appendix~\ref{sec15}.
Its dimensions depend only on $P$ and are computable in $P^{O(1)}$ time, since $\lceil c\log_2P\rceil$ is the bit length of $P^c-1$ for each positive integer constant $c$.

If Lemma~\ref{lem02} reports that the formula is unsatisfiable, reject immediately.
Otherwise, given good advice, we can construct the entire processing-time matrix in time $N^{O(1)}$.
The machine count in Section~\ref{sec10} gives $n\le m$ and $4^P\le m$.
Thus for a constant $b_0>0$,
\[
 4^P\le m\le 2^{b_0P},\qquad
 1\le p_{ij}\le 1+(nm+1)4^P\le 1+(m^2+1)m.
\]
Each machine has exactly one non-unit operation.

The makespan bounds in the two cases give a fixed rational constant $a_0>0$ such that for sufficiently large $P$,
\[
 \begin{aligned}
 \mbox{Satisfiable}\quad &{\rm OPT}\le (2P-1)^2 V+nm\le 5P^2V,\\
 \mbox{Unsatisfiable}\quad &{\rm OPT}>P\Delta\ge a_0P^3V.
 \end{aligned}
\]
Fix $0<c_0<a_0/(5b_0)$.
Suppose a deterministic polynomial-time algorithm achieves ratio at most $c_0\log m$ on all the instances constructed with good tables for sufficiently large $P$.
Its makespan is below $a_0P^3V$ for satisfiable formulas, whereas every feasible schedule exceeds this threshold for unsatisfiable formulas.
We obtain a single polynomial-time procedure that decides {\sc SAT} correctly with any good table.
Before calling the algorithm, check only that the construction succeeded and the instance meets the input restrictions.
The procedure need not decide whether the table is good.
Reject on failure or after a fixed polynomial time bound sufficient for good tables.
Solve the finitely many small input lengths by brute force.

First we show that ${\rm NP}\subseteq{\rm QP}$, where ${\rm QP}$ denotes deterministic quasi-polynomial time.
We use the self-reduction argument of Karp and Lipton~\cite[Lemma~5.1]{KL82}.
For a formula of length $q$, all restrictions obtained by fixing variables have length $q^{O(1)}$.
Thus one string of $(\log(2q))^{O(1)}$ bits can store a table for every possible prime $P=O(\log(2q))$ used by these queries.
At least one such string supplies good tables for all queries.
For each candidate string, fix the variables in turn, choosing zero if the procedure accepts the corresponding restriction and one otherwise.
Check the resulting assignment directly against the original formula.
This check rules out false positives, and a string of good tables preserves satisfiability at every step.
Enumeration therefore decides {\sc SAT} in time $2^{(\log(2q))^{O(1)}}$.
The inclusion follows by NP-completeness.

We next show that $\Sigma_2^{\rm P}\subseteq{\rm QP}$.
The inner universal test is in ${\rm coNP}\subseteq{\rm QP}$, so guessing the outer witness gives a nondeterministic quasi-polynomial-time algorithm.
On inputs of length $\ell\ge 1$, bound its time by $f(\ell)=2^{(1+\lfloor\log(\ell+2)\rfloor)^a}$ for a sufficiently large fixed integer $a$.
The language padded to length $f(\ell)$ belongs to ${\rm NP}$ and hence to ${\rm QP}$.
Indeed, the time translation theorem~\cite[Theorem~7.3(b)]{Mey16} applies with the monotone time-constructible function $g(s)=s^2$,
since $f(\ell)\ge\ell$ and we can write $1^{f(\ell)}$ from $1^\ell$ in $O(f(\ell)^2)$ time.
Simulating the deterministic algorithm on the padded input still takes quasi-polynomial time in $\ell$.

Finally, given $1^P$ and a prefix $v$, ask whether $v$ extends to a table for which the verifier rejects every certificate.
By Lemma~\ref{lem03}, both the table and the certificate have length $P^{O(1)}$, and verification takes $P^{O(1)}$ time.
This is a $\Sigma_2^{\rm P}$ query on an input of length $P^{O(1)}$.
The empty prefix has a good extension.
At each step append zero if the resulting prefix has a good extension, and append one otherwise.
This preserves the invariant until the entire table is fixed.
For the original input of length $N$, all $P^{O(1)}$ queries together take $2^{(\log P)^{O(1)}}=N^{o(1)}$ time because $P=\Theta(\log N)$.
Using the resulting good table in the polynomial-time procedure gives ${\rm P}={\rm NP}$.
\end{proof}

\section{Corollaries for $h$ and $r$ in flow-shops}\label{sec23}

\subsection{Upper bounds}

The algorithm of Section~\ref{sec02} already gives the $O(h)$ bound.
Rounding produces at most $h$ nominal lengths, and the batches of each length take $O(B)$ time in total.
For the simultaneous bound in Corollary~\ref{cor01}, we use a time unit based on $r+1$ in place of $m$.
When $\lambda_j>0$, each shortest operation of job $j$ rounds up to one unit, and there may be $m$ of them.
We merge consecutive shortest operations before batching to control their total nominal length.

\paragraph{Modified algorithm.}
Put $k = r + 1 \le m$, $\Delta_k = B/k$, and $A_k = \lfloor m/k\rfloor$.
Take $D_k$ to be the smallest power of two at least $k$.
After deleting zero-length operations, form intervals separately for each job.
Keep each long operation as a singleton.
When $\lambda_j>0$, split each run of shortest operations from left to right into intervals of $A_k$ machines, with the last interval possibly shorter.

Each interval $o$ belongs to a job $j$ and covers a set $I_o$ of consecutive machines.
Round long operations as in Section~\ref{sec02} using $\Delta_k$ and assign nominal length $\hat p_o = 1$ to every interval of shortest operations.
All operations in $o$ have the same processing time, so we can set $c_o = p_{ij}/(\Delta_k \hat p_o)$ using any $i \in I_o$.
Batch the intervals as in Section~\ref{sec02} with $D_k$ in place of $D_m$, giving each interval one position.
In the shift matrix enter $w_{d_o} c_o$ in the corresponding rows for each machine $i \in I_o$.

Process batches in order.
Within each batch, sort the intervals on each machine by nonincreasing left endpoint, breaking ties by job index.
Start each operation as soon as both its machine and its job are ready, respecting these orders.
Restore zero-length operations by Observation~\ref{obs01}.

\begin{proof}[Proof of Corollary~\ref{cor01}]
Each job has at most $r+1=k$ runs of shortest operations.
As $A_k \ge m/(2k)$, splitting the runs gives at most $m/A_k + k \le 3k$ intervals of shortest operations.
Each such interval has total processing time at most $A_k\lambda_j \le A_k B/m \le \Delta_k$.
Merging therefore preserves the rounded length of each shortest operation.
Since $B/\Delta_k = k$, there are at most $\min\{h,1+\lceil\log k\rceil\}$ nominal lengths and their sum in a job is at most $3k + 2B/\Delta_k + r < 6k$.

The proof of Lemma~\ref{lem01} now applies with $k$ in place of $m$ in the load and position bounds.
Indeed, positions are $O(k)$ by the nominal length bound.
Each job's intervals are disjoint, and for each machine and each interval, respectively,
\[
 \sum_{o:\,i\in I_o}\hat p_o c_o \le B/\Delta_k = k,\qquad
 |I_o| c_o^2 \le (|I_o| c_o)^2 \le 1.
\]
In computing $\Phi_H$ for machine $i$ and length $\hat p$, each interval $o$ with $i\in I_o$ and $\hat p_o=\hat p$ contributes mass $c_o$ at its position.
The first inequality gives $\Phi_{2D_k} \le k/(2D_k) \le 1/2$.
The second gives the same column norm bound, since an interval contributes once for each machine it uses at each dyadic length.
Thus batch indices increase along each job, each nominal length $\hat p$ gives $O(k/\hat p)$ batches, and each batch has load $O(\Delta_k \hat p)$ on every machine.

To bound the duration of a batch, join successive operations on each machine and in each job by directed edges.
A job has at most one interval in the batch.
Job edges increase the machine index by one, and machine edges follow a fixed total order of intervals, so the graph is acyclic.
The earliest schedule has integer start times and duration equal to the maximum total processing time of a directed path.

Consider a path starting on machine $i$.
The machine index never decreases and the left endpoints never increase, so every interval on the path contains $i$.
The first operation from each interval thus costs in total at most the batch load on $i$, since processing times are constant within an interval.
All further operations are reached by job edges, as a machine edge moves strictly forward in the interval order.
The final interval contains both the first and last machines, so there are at most $A_k-1$ job edges.
They add at most $(A_k-1)B/m\le\Delta_k$, since only shortest operations can follow such edges.

Thus each nominal length costs $O(\Delta_k k) = O(B)$ in total.
Since $k = r + 1$, the resulting feasible schedule has makespan $O(B\min\{h,\log(r+2)\})$.
Given the orders, compute start times within each batch in increasing machine order, then add prefix sums of batch durations.
Both passes take linear time.
There are $O(nk)$ columns over all rounds.
Counting row contributions by original operations gives at most $O(nm\log(2m))$ rows per round, so the running time bound of Section~\ref{sec02} still applies.
\end{proof}

\subsection{Lower bounds}

\begin{proof}[Proof of Corollary~\ref{cor02}]
In Section~\ref{sec10} every level occurs on the first selected subline.
There are at least $P$ jobs, so each job has unit operations on other jobs' machines.
Thus $h=P+1$, and the job using level $P$ on its first subline gives $4^P\le r\le m$.
Both $h$ and $\log(r+2)$ therefore tend to infinity and are $O(\log m)$ on this family.
The proof of Theorem~\ref{thm02} forces a ratio exceeding $c_0\log m$ on instances of this family for arbitrarily large $P$, giving both claims.
\end{proof}

\section{A $4/3$ lower bound for open-shops}\label{sec13}

To prove Theorem~\ref{thm03}, we start from monotone not-all-equal $3$-SAT, as do Williamson et al.~\cite{WHH97} (\href{https://pure.tue.nl/ws/files/2365605/427138.pdf\#page=7}{technical report, p.~5}).
Each clause contains three unnegated variables, with repetitions allowed.
We seek an assignment of signs to the variables so that each clause contains both signs.
NP-completeness follows from that of not-all-equal $3$-SAT.
For each variable $x$, replace every $\neg x$ by the same new variable $y_x$ and add the clause $(x,x,y_x)$ to force opposite signs.
Assume that there is at least one clause and discard unused variables.

We represent the open-shop by a simple bipartite graph with machines $M$ on one side and jobs $J$ on the other.
Each positive-length operation is an edge of the corresponding length and occupies both endpoints throughout its execution.
The zero-length operations at non-edges can all take place at time $0$.

\begin{observation}\label{obs02}
If all edge lengths are integers, then rounding all start times down simultaneously preserves feasibility and rounds the makespan down.
\end{observation}
\begin{proof}
For an edge $e = (i,j)$, write $S_e = S_{ij}$ and $p_e = p_{ij}$.
If two edges share an endpoint and $S_e + p_e \le S_f$, then $\lfloor S_e\rfloor + p_e \le \lfloor S_f\rfloor$.
Thus every pair retains its order.
Each completion time rounds down as well, and taking the maximum of finitely many numbers commutes with rounding down.
\end{proof}

We consider only integral schedules and call $[t,t + 1)$ slot $t$.
A seven-slot schedule has makespan at most $7$.

The key to Theorem~\ref{thm03} is to keep all occurrences of a variable consistent even with one extra slot.
We encode a sign by the order of two edges of length $3$ so that a satisfying assignment fits in six slots and any seven-slot schedule yields a satisfying assignment.

\subsection{Construction and properties of the variable gadget}

A \emph{star} consists of two edges of length $3$ with a common center.
Its leaves, the \emph{entry} and \emph{exit}, lie on the same side of the bipartition.
Distinct stars are vertex-disjoint.
In a seven-slot schedule, call the first star edge \emph{early} and the second \emph{late}, and give each leaf the designation of its star edge.
A \emph{mixed edge} joins an early leaf of one star to a late leaf of another.
A \emph{unit edge} has length $1$.

\begin{lemma}\label{lem06}
No edge of length $2$ is mixed.
Each leaf is incident to at most two mixed unit edges.
If there are two, one uses slot $6$ at an early leaf or slot $0$ at a late leaf.
\end{lemma}
\begin{proof}
Early edges start at time $0$ or $1$ and late edges at time $3$ or $4$.
Thus early edges occupy slots $1,2$ and late edges occupy slots $4,5$, leaving only the non-consecutive slots $0,3,6$ for mixed edges.
An early edge also occupies one of slots $0,3$, and a late edge one of slots $3,6$.
This leaves at most two available slots, including the required slot if both are used.
\end{proof}

\begin{figure}[htbp]
\centering
\begin{tikzpicture}[font=\normalsize,x=.063\linewidth,y=1cm,thick]
\foreach \i in {0,1}{
  \node[circle,inner sep=2pt,draw=accent,fill=accent!8] (p\i) at (0,1.15*\i) {E};
  \node[draw=ink,inner sep=3pt,fill=ink!7] (l\i) at (1.75,1.15*\i) {L};
  \node[circle,fill=black!70,inner sep=1.8pt] (z\i) at (2.75,1.15*\i) {};
  \node[draw=ink,inner sep=3pt,fill=ink!7] (r\i) at (3.75,1.15*\i) {E};
  \node[circle,inner sep=2pt,draw=accent,fill=accent!8] (q\i) at (5.5,1.15*\i) {L};
  \draw[ink] (l\i) -- (z\i) -- (r\i);
}
\foreach \i in {0,1}{
  \foreach \j in {0,1}{
    \draw[accent] (p\i) -- (l\j);
    \draw[accent] (r\i) -- (q\j);
  }
}
\node[above] at (1.75,1.52) {Pair 1};
\node[above] at (3.75,1.52) {Pair 2};
\node[below] at (0.88,-0.41) {$K_{2,2}$};
\node[below] at (4.62,-0.41) {$K_{2,2}$};
\begin{scope}[shift={(8,0)},x=.057\linewidth]
\foreach \y/\labeltext in {1.15/{Early},0/{Late}} {
  \node[anchor=east] at (-0.16,\y) {\labeltext};
  \draw[black!23,thin] (0,\y-0.33) rectangle (7,\y+0.33);
  \foreach \i in {1,...,6}{\draw[black!23,thin] (\i,\y-0.33) -- (\i,\y+0.33);}
}
\foreach \i in {0,...,7}{\node[below] at (\i,-0.41) {$\i$};}
\fill[accent!24] (1,0.82) rectangle (4,1.48);
\fill[ink!21] (3,-0.33) rectangle (6,0.33);
\fill[red!16] (3,-0.33) rectangle (4,1.48);
\draw[accent] (1,0.82) rectangle (4,1.48);
\draw[ink] (3,-0.33) rectangle (6,0.33);
\node at (2,1.15) {$[1,4)$};
\node at (5,0) {$[3,6)$};
\node[red!60!black,above] at (3.5,1.52) {Overlap};
\end{scope}
\end{tikzpicture}
\caption{If both leaves in the first pair are late, all eight unit edges on the two sides are mixed.
The letters E and L mark early and late leaves in the assumed schedule, and the dots denote star centers.
The intervals on the right show the forced overlap at each center.}\label{fig01}
\end{figure}
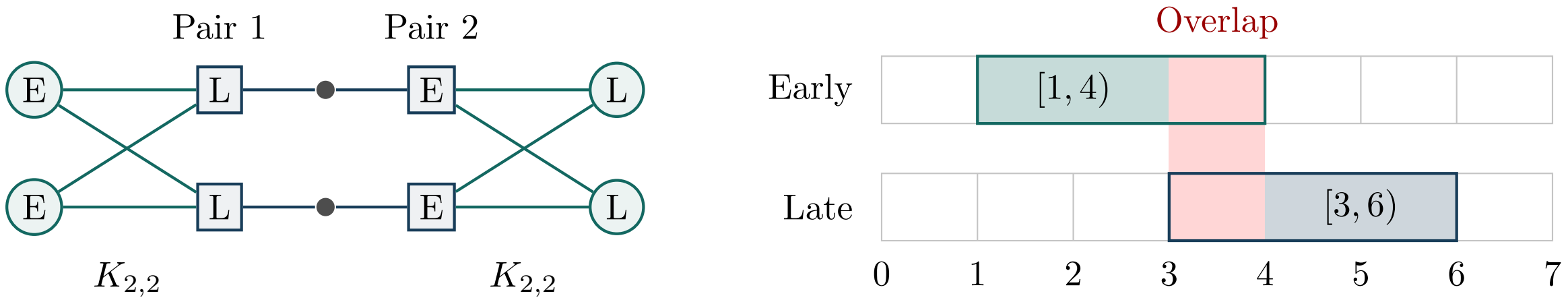

\begin{lemma}\label{lem07}
Choose one leaf from each of two stars as the first pair and let the remaining leaves form the second pair.
Take four distinct leaves outside the two stars, two early and two late.
Use unit edges to form a $K_{2,2}$ between the early leaves and the first pair and another between the late leaves and the second pair.
Then the first pair cannot both be late.
\end{lemma}
\begin{proof}
Otherwise both leaves of the second pair are early, making all eight unit edges mixed.
By Lemma~\ref{lem06}, each outside early leaf uses slot $6$ once.
The two edges in that slot must meet distinct leaves of the first pair, forcing both late star edges into $[3,6)$.
Similarly, each outside late leaf uses slot $0$ once, forcing both early star edges into $[1,4)$.
The two edges at each center conflict in slot $3$, as shown in Figure~\ref{fig01}.
\end{proof}

We now use these two restrictions to make all occurrences of a variable agree.
The gadget consists of a main chain of stars, extensions at both ends, and a short chain for each occurrence.
On the main chain and each occurrence chain, a \emph{link} joins the exit of one star to the entry of the next.
Consecutive stars have their leaves on opposite sides.
Call the early or late designation prescribed for a positive variable the \emph{reference designation}.
Number the stars from $0$ on both the main chain and the occurrence chains below.
Even-indexed stars have leaves on side $M$ and early entries, and odd-indexed stars have leaves on side $J$ and late entries.
The endpoints of each link therefore have the same reference designation.

For a variable $x$ with $k_x$ occurrences, the main chain has $16k_x + 1$ stars.
All links have length $2$, with $8k_x$ joining early leaves and $8k_x$ joining late leaves.
Starting at the first entry and the last exit, extend the chain by $4k_x$ stars at each end.
At each step, join the current leaf by a unit edge to the entry of a new star, give this entry the same reference designation, and continue from the new exit.
The two starting leaves lie on side $M$, one early and one late.
Each step again gives one early and one late entry, and one early and one late exit, on side $J$ at odd steps and side $M$ at even steps.

Assign to each new entry two main-chain links with its reference designation.
From each link, join the endpoint on the opposite side to the entry by a unit edge.
The $4k_x$ entries of each designation use exactly the $8k_x$ corresponding links and only one endpoint per link.
Call each new exit a \emph{supply leaf}.
By side and reference designation, the supply leaves form four classes of size $2k_x$.

Given a seven-slot schedule, assign a positive sign if the first entry of the main chain is early and a negative sign otherwise.
The \emph{expected designation} of each leaf is its reference designation for a positive sign and the reverse for a negative sign.
By Lemma~\ref{lem06}, no main-chain link is mixed, so every leaf on the main chain has its expected designation.
If the current leaf has its expected designation, then it and the two chosen main-chain leaves all have the designation expected of the new entry.
The opposite designation would make all three edges mixed, contradicting Lemma~\ref{lem06}.
Induction gives the expected designation at every supply leaf.

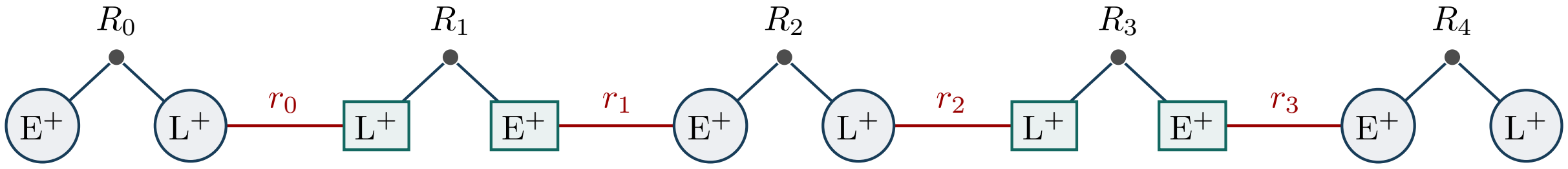
\begin{figure}[htbp]
\centering
\begin{tikzpicture}[font=\normalsize,thick,x=.069\linewidth,y=1cm]
\foreach \i in {0,1,2,3,4}{
  \coordinate (a\i) at (3*\i,0);
  \coordinate (b\i) at (3*\i+1.33,0);
  \node[fill=black!70,circle,inner sep=1.6pt,label=above:{$R_{\i}$}] (m\i) at (3*\i+0.665,0.70) {};
  \draw[ink] (a\i) -- (m\i) -- (b\i);
}
\foreach \i/\j in {0/1,1/2,2/3,3/4}{
  \draw[red!60!black] (b\i) -- node[above] {$r_{\i}$} (a\j);
}
\foreach \i in {0,2,4}{
  \node[circle,fill=ink!8,draw=ink,inner sep=2pt] at (a\i) {${\rm E}^{+}$};
  \node[circle,fill=ink!8,draw=ink,inner sep=2pt] at (b\i) {${\rm L}^{+}$};
}
\foreach \i in {1,3}{
  \node[fill=accent!9,draw=accent,inner sep=3pt] at (a\i) {${\rm L}^{+}$};
  \node[fill=accent!9,draw=accent,inner sep=3pt] at (b\i) {${\rm E}^{+}$};
}
\end{tikzpicture}
\par\medskip
\begin{tabular}{cccc}
\toprule
Side & Reference & Leaves in the pair & Two supply leaves \\
\midrule
$M$ & Early & Entries of $R_2,R_4$ & Early on $J$ \\
$M$ & Late  & Exits of $R_0,R_2$   & Late on $J$ \\
$J$ & Early & Exits of $R_1,R_3$   & Early on $M$ \\
$J$ & Late  & Entries of $R_1,R_3$ & Late on $M$ \\
\bottomrule
\end{tabular}
\caption{Five stars for one occurrence and the four pairs of leaves.
Circles lie on side $M$ and squares on side $J$.
The labels ${\rm E}^{+}$ and ${\rm L}^{+}$ give the early and late designations prescribed for a positive variable.
For each pair, add all four unit edges to the two corresponding supply leaves.}\label{fig02}
\end{figure}

It remains to transmit the sign from the supply leaves to the clauses.
For each occurrence, build a chain of five stars $R_0,\ldots,R_4$ with a unit link $r_i$ from the exit of $R_i$ to the entry of $R_{i+1}$ for $0 \le i \le 3$.
Group the eight endpoints of these four links into pairs by side and reference designation, as in Figure~\ref{fig02}.
Join each pair by a $K_{2,2}$ of unit edges to two supply leaves on the opposite side with the same reference designation.
Each occurrence needs two supply leaves of each class, so we can use each supply leaf exactly once.

\begin{lemma}\label{lem08}
In any schedule of makespan at most $7$, the entry of $R_0$ is early if and only if the corresponding variable is positive.
\end{lemma}
\begin{proof}
Since the endpoints of $r_i$ have the same reference designation, the four supply leaves adjacent to them all have the same actual designation.
If $r_i$ were mixed, one endpoint would disagree with its supply leaves and hence meet three mixed unit edges, including $r_i$, contrary to Lemma~\ref{lem06}.
Thus no $r_i$ is mixed, so either all five stars follow their expected designations or all five reverse them.
In the latter case, take the two leaves of $R_1,R_3$ expected to be early as the first pair and the other two as the second pair.
These two pairs on side $J$ in Figure~\ref{fig02} receive two early and two late supply leaves, respectively.
Lemma~\ref{lem07} rules out both leaves of the first pair being late.
\end{proof}

Conversely, either sign admits a six-slot schedule of the entire gadget.
First take a positive variable.
Early edges use $[0,3)$ and late edges use $[3,6)$.
Leaves of the same designation have the same three free slots, called the first, middle, and last.
Use the middle slot for the unit edges that extend the main chain at its two ends and for each $r_i$.
Split each $K_{2,2}$ into two perfect matchings and use the first and last slots, respectively.
The two unit edges from the main chain to each new entry also use the first and last slots.
Only one endpoint of each main-chain link meets such a unit edge, so the link can use the two consecutive slots left at that endpoint.
For a negative variable, replace every interval $[s,t)$ in this schedule by $[6 - t,6 - s)$.
In each occurrence, only the star edge meets the entry of $R_0$, leaving that entry available for a connection to the clause.

\subsection{The reduction and the makespan gap}

For each occurrence, start a new path at the entry of $R_0$ with successive edge lengths $(2,4,2)$.
Its other endpoint lies on side $J$.
For each clause, create a vertex on side $M$ and join it to the three path endpoints by \emph{readout edges} of length $2$.
The endpoints are distinct even for repeated variables, so the bipartite graph is simple.

Suppose first that the formula has a satisfying assignment.
Schedule each variable gadget in six slots according to its sign.
For a positive sign, put the three path edges in $[4,6),[0,4),[4,6)$, respectively.
For a negative sign, reflect these intervals about time $3$.
In each clause, put one positive readout edge in $[0,2)$, one negative readout edge in $[4,6)$, and the remaining edge in $[2,4)$.
The middle interval is available for either sign.
Each star center has load $6$, so ${\rm OPT} = 6$.

Conversely, suppose a seven-slot schedule exists.
Assign signs according to the first entries of the main chains.
From the exit of $R_0$, walk through its center and entry, then along the new path and readout edge to the clause vertex.
Denote these six edges in order by $e_1,\ldots,e_6$.
Write $e \prec f$ if $e$ finishes by the time $f$ starts.
Consecutive edges share an endpoint, and any three consecutive edges have total length at least $8$.
Hence the comparisons must alternate.
For a positive sign, Lemma~\ref{lem08} gives $e_2 \prec e_1$ and thus the following order, with lengths shown below the edges.
\[
 \underbrace{e_1}_{3} \succ \underbrace{e_2}_{3}
 \prec \underbrace{e_3}_{2} \succ \underbrace{e_4}_{4}
 \prec \underbrace{e_5}_{2} \succ \underbrace{e_6}_{2}.
\]
The positive readout edge $e_6$ precedes $e_5$ and so lies in $[0,5)$.
For a negative sign all comparisons reverse and $e_6$ lies in $[2,7)$.
The three readout edges at a clause vertex have total length $6$ and cannot fit in a common interval of length $5$.
Thus each clause contains both signs.

If the formula is unsatisfiable, Observation~\ref{obs02} rules out any makespan strictly below $8$.
For any formula, we can give every variable a positive sign, move the last edge of each new path from $[4,6)$ to $[6,8)$, and place the three readout edges of each clause in $[0,2),[2,4),[4,6)$.
Thus ${\rm OPT} = 8$ in the unsatisfiable case.

The gap is now established, but the two sides may have different sizes and some vertices may have load less than $6$.
The following construction enforces both restrictions while preserving the optimum.

\begin{lemma}\label{lem09}
Let a simple bipartite graph with positive integer edge lengths have $N_{\rm v}$ vertices and optimal makespan ${\rm OPT} \ge 6$.
If the load $\ell_v$ and degree $d_v$ of every vertex $v$ satisfy $3 \le \ell_v \le 6$ and $\ell_v - d_v \ge 2$, then six copies and additional unit edges suffice to construct a simple bipartite graph with the same optimal makespan.
The resulting graph has $3N_{\rm v}$ vertices on each side, each of load $6$ and degree at most $4$.
\end{lemma}
\begin{proof}
Take three copies of the graph and three more with the sides interchanged, numbering each triple $0,1,2$.
For each $v$ and integer $0 \le b < 6 - \ell_v$, join original copy $u$ of $v$ to interchanged copy $(u + b) \bmod 3$ of $v$ by a unit edge for $u = 0,1,2$.
For fixed $v,b$ the three edges form a matching, and the deficit of at most $3$ ensures that distinct values of $b$ give no parallel edges.
Each side now has $3N_{\rm v}$ vertices, and every vertex has load $6$ and degree $d_v + 6 - \ell_v \le 4$.

By Observation~\ref{obs02}, the original graph has an optimal integral schedule of makespan ${\rm OPT}$.
Repeat this schedule in all six copies.
The copies of $v$ have the same ${\rm OPT} - \ell_v \ge 6 - \ell_v$ free slots, so assign a distinct free slot to the matching for each $b$.
The matchings for distinct original vertices are vertex-disjoint, so these choices are independent.
Conversely, restricting a schedule to any original copy recovers a schedule of the original graph.
Thus the optimum is unchanged.
\end{proof}

\begin{proof}[Proof of Theorem~\ref{thm03}]
For each vertex $v$, denote its load and degree by $\ell_v,d_v$.
With all signs positive, the chains and new paths fit in six slots.
Adding the readout edges gives load $4$ at the new endpoint of each path on side $J$ and $6$ at each clause vertex.
Hence $\ell_v \le 6$.
Every vertex meets an edge of length at least $3$ or at least two edges of length $2$, so $\ell_v \ge 3$ and $\ell_v - d_v \ge 2$.
Thus the original graph has optimal makespan ${\rm OPT} \in \{6,8\}$ and satisfies the load and degree conditions of Lemma~\ref{lem09}.
Applying the lemma preserves the optimum, gives the two sides equal size, and makes every vertex have load $6$ and degree at most $4$.
All added edges have unit length, so $p_{ij} \in \{0,1,2,3,4\}$.

A variable $x$ with $k_x$ occurrences uses $29k_x + 1$ stars.
Each occurrence adds three path vertices, and each clause adds one vertex.
With $q$ clauses there are $3q$ occurrences, so the graph has $271q$ vertices plus three per variable.
After padding, each side has $813q$ vertices plus nine per variable.
Since every variable occurs, there are at most $3q$ variables and hence at most $813q + 9(3q) = 840q$ vertices on each side.
The construction takes a polynomial number of elementary operations.
A polynomial-time algorithm with approximation ratio $\rho < 4/3$ would return a makespan of at most $6\rho < 8$ for a satisfiable formula and at least $8$ otherwise.
This would decide satisfiability in polynomial time, implying ${\rm P} = {\rm NP}$.
\end{proof}

\section{Conclusions}
In this paper, we studied the approximation bounds for classic flow-shop and open-shop scheduling.
We first proved that the best approximation ratio of $\Theta(\log m)$ achievable in deterministic polynomial time for flow-shop makespan minimization $F\Vert C_{\max}$,
where $m$ is the number of machines, assuming P $\ne$ NP, and we proposed a deterministic polynomial-time $O(\log m)$-approximation algorithm.
We also obtained tight bounds of $\Theta(h)$ and $\Theta(\log(r+2))$, where the parameter $h$ counts the distinct processing times and
the parameter $r$ is the maximum of the number of operations, over jobs, longer than the job's shortest operation.
For the open-shop makespan problem $O\Vert C_{\max}$, we showed that it is NP-hard to distinguish optimal makespans of $6$ and $8$ even when every machine and every job has load $6$.
This settles the $(6,8)$ case of Woeginger's open question and raises the inapproximability bound from $5/4$ to $4/3$, assuming P $\ne$ NP.

\section*{Declarations}
\paragraph*{Data availability.}
None.

\paragraph*{Interests.}
The authors declare that they have no known competing financial interests or personal relationships that could have appeared to influence the work reported in this paper.
%

\paragraph*{Declaration of generative AI and AI-assisted technologies.}
We used OpenAI Codex for this research, working in parallel across multiple sessions.
The AI assisted us in developing the approximation algorithms and inapproximability proofs for flow-shop scheduling,
refining the reduction for open-shop scheduling, and simplifying and checking the proofs.
It also assisted in preparing the manuscript.
We formalized the approximation guarantees and hardness reductions in Lean, assuming the cited results and standard computational models.
The Lean proofs are available at \url{https://github.com/jiaxuanma0311-prog/flow-shop-and-open-shop-lean}.
We gratefully acknowledge the substantial assistance of AI throughout this work.
We take full responsibility for the correctness of the results and the contents of this paper.

\clearpage
\appendix

\section{Proof of Lemma~\ref*{lem03} (Increasing Paths)}\label{sec14}

A table that accommodates one path need only contain one pair per position on that path.
Lemma~\ref{lem03} says that accommodating most paths from a suitable family forces the table to offer $\Omega(s)$ slots per position on average.
The family must use only $O(P)$ random bits even when a path has $4^P$ positions.

We generate a path by visiting leaves of a binary tree from left to right.
In the untruncated reference tree the left child is visited more often but produces fewer positions per visit.
The two children thus contribute equally in expectation.
Each is also equally likely to be the last child visited.
These two identities let us compare the reading time at a random position with the time at which the path leaves its subtree.

Section~\ref{sec15} generates the tree from a short seed.
Section~\ref{sec17} tracks the time spent in each subtree by a greedy reader.
Section~\ref{sec19} shows that the reading times cannot concentrate on too few slots.

\subsection{Generating paths from short seeds}\label{sec15}

Fix a small constant $\beta=2^{-b}\le1/4$ to be chosen at the end, and put $\rho=1/(1+2\beta)$.
For a required length $s=4^a$, $a\in[P]$, let $S=\rho^{-L}$ be the largest such power with $L$ a nonnegative integer and $S\le s/4$.
Thus $s/6<S\le s/4$.
Positions are the $J_0=2^{d_*}$ binary strings of length $d_*=C_\beta P$ in lexicographic order.
Take the integer $C_\beta$ large enough that $J_0\ge4^P$ and
$\Pr\{\operatorname{Bin}(d_*,1/2)<P+L\}\le 2^{-10P}$
for all such $s$.
This is possible by a binomial tail bound since $L\le 2P/\log_2(1/\rho)$.

\paragraph{The reference tree.}
Choose $k$ uniformly from $0,\ldots,K-1$, where $K$ is the largest power of two at most $P$.
Read a uniform position up to and including its $k$th zero, taking the empty prefix for $k=0$.
Use this prefix as the root with budget $S$.
If there are fewer than $k$ zeros, the whole string is a truncated root with budget $S$ and empty output, even for $S=1$.

In all other cases, at a visited prefix $I$ of budget $s_I=1$, output one position by appending a fresh uniform suffix.
At depth $d_*$ truncate with empty output only if the budget still exceeds one.
At every remaining node use a fresh independent choice,
\[
 \begin{array}{c|ccc}
  \text{children visited}& I0\ \text{only}& I1\ \text{only}& I0\ \text{then}\ I1\\ \hline
  \text{probability}&1/2&1/2-\beta&\beta .
 \end{array}
\]
The budgets are $s_{I0}=\rho s_I$ and $s_{I1}=s_I$.
Finish each subtree before visiting the next, so the output is strictly increasing.
For fixed $k$ the possible roots partition the positions, as do the terminal prefixes, including truncations.
Write $\mu_I=2^{-|I|}$ for the fraction of positions with prefix $I$.
The two visit probabilities are $1/(2\rho)$ and $1/2$, so induction gives
\begin{equation}\label{eq07}
 \Pr(I\text{ visited}\mid k)\,s_I=S\mu_I.
\end{equation}

Without the depth limit, the number of outputs below a visited node has the geometric law on the positive integers with mean $s_I$.
Indeed, at budget $\rho^{-j}$ its probability generating function satisfies $g_0(z)=z$ and
\[
 g_j=\tfrac12g_{j-1}+(\tfrac12-\beta)g_j+\beta g_{j-1}g_j,
 \qquad g_j=\frac{\rho g_{j-1}}{1-(1-\rho)g_{j-1}}\quad (j>0).
\]
Each chain of successive right children terminates almost surely, and substitution proves the claim by induction.
The second moment is at most $2s_I^2$.
The expected loss at truncations is at most $2^{-10P}S$ by~\eqref{eq07}, since a truncated prefix has fewer than $k+L$ zeros.
For a truncated root continue the unbounded process until the initial string reaches its $k$th zero.

\paragraph{Reusing randomness.}
Divide the traversal into blocks of $g=\lfloor\log_2P\rfloor$ levels.
At each nonterminal block root scan the complete binary tree of depth $g$ in pre-order, reading one symbol for each of its $W=2^{g+1}-1<2P$ nodes.
Ignore inactive nodes and all descendants of terminal nodes.
At each active internal node above the boundary, $b$ bits of its symbol choose the children.
Call a fresh block at each active nonterminal boundary node.
At an active terminal, on or above the boundary, call the terminal generator instead.
The scan need only remember pending choices along the current branch, at most four bits per level.
The node being scanned is fixed by the step number.

Before reading a row, fix $d_{\rm seed}$ as the maximum of $1$ and the seed lengths of all possible calls in the block, including those that will be inactive.
For each block, draw a uniform row from the same advice table of width $W$.
Each symbol contains the branch bits and $t_{\rm mix}=\lceil60\log_2P\rceil$ ports of the graph from Section~\ref{sec04}.
Choose a uniform $d_{\rm seed}$-bit string $U_{\rm seed}$ independently of the row.
For a call at step $j$, start afresh from $U_{\rm seed}$ and follow the ports of symbol $j$ on the set of these strings.
Use the endpoint as the seed for that call, ignoring any surplus trailing bits.
A terminal call uses seed bits for its uniform suffix.
For every fixed row each endpoint is uniform, since every port acts by a permutation.

Put $\delta=P^{-110}$.
The alphabet size is at most $P^{b_{\rm adv}}$ for a fixed integer $b_{\rm adv}$.
Use $2^{\lceil(b_{\rm adv}+1000)\log_2 P\rceil}$ rows.
Require that for every deterministic program reading the $W$ symbols once in order, with at most $P^{500}$ states per layer, the acceptance probabilities on a uniform row and on independent uniform symbols differ by at most $\delta$.
For independent uniform entries, Hoeffding's inequality bounds the failure probability for one program by $2\exp(-2P^{b_{\rm adv}+780})$.
A description of the transitions, initial state and accepting set takes $O(P^{b_{\rm adv}+501}\log P)$ bits, so a union bound gives a good table.
A violating program certifies bad advice.
Simulate it on all rows and propagate counts under independent symbols.
The counts have $O(W\log P)$ bits, giving verification time $P^{O(1)}$.

Each block adds only $O(\log P)$ row bits to the maximum seed length of its calls.
There are $O_\beta(P/\log P)$ blocks along a branch, and the initial prefix and final suffix each need at most $d_*$ bits.
Pad to one seed length $O_\beta(P)$ for all $k,s$, including the bits for choosing $k$.
The graphs, traversals and all outputs can be enumerated in $2^{O_\beta(P)}$ time.

Adjust the length only once, at the root.
Keep the first $s$ positions if there are too many, or add unused positions and sort if there are too few.
For each $k$ the probability of shortening the output is at most $1/4+o(1)$.
Indeed, the probability of making any specified call in a block changes by at most $\delta$ from the independent scan, since the scan control and one flag suffice to test it.
Under independent choices the expected sum of budgets at calls is the starting budget by~\eqref{eq07}.
Each call has at most this starting budget and, conditional on the row, has a uniform seed.
Induction from the terminals therefore bounds the expected length before adjustment by
$S(1+W\delta)^{d_*}\le(1+o(1))s/4$.
Markov's inequality gives the claim.

\paragraph{Reading the table.}
Fix a table $\mcA$ satisfying the $7/8$ hypothesis of Lemma~\ref{lem03}.
Add a blank initial slot, shift all records by one and pad with blank slots to the next power of two $T\le2sP$.
The clock starts at $1$.
For each position, advance to its earliest available slot strictly after the current time, or to $\infty$ if none exists.
This greedy rule succeeds exactly on readable strings.
Every string acts monotonically on the clock, with $\infty$ absorbing.

For analysis only, modify the independent reference traversal.
At the end of each block subtree, including all calls below it, mark the latest $\eta=P^{-100}$ fraction of exit times for the given input time, breaking ties with fresh randomness.
On a mark restore the input time.
The cutoff is fixed in advance from the law with descendant corrections already made.
Continue the traversal even at $\infty$ and decide ancestor marks only upon exit.

Call a value of $k$ good if the conditional probability of reading the adjusted length-$s$ path is at least $3/4$.

\begin{claim}[Short-seed simulation]\label{clm01}
Under the $7/8$ hypothesis of Lemma~\ref{lem03}, at least half the values of $k$ are good.
For every good $k$, the corrected reference traversal finishes at a finite time with probability at least $1/2-o(1)$.
\end{claim}

\begin{proof}
The failure probability after adjustment averages at most $1/8$ over $k$, so it exceeds $1/4$ for at most half the values.
For each good $k$, inserting positions cannot turn an unreadable string into a readable one, and shortening occurs with probability at most $1/4+o(1)$.
Hence the generated string is readable before adjustment with probability at least $3/4-1/4-o(1)=1/2-o(1)$.

We compare the corrected clock with the clock of this unadjusted string, one block at a time.
Fix a block, an input time and a finite threshold.
As a benchmark use independent symbols and give each call to the already constructed generators an independent seed.
We show that the probability of finishing above the threshold changes by $O(W\delta)$ when the block uses its actual row and shared seed.

First keep the symbols independent and fix the branch bits.
Replace the independent seeds by walk endpoints from right to left.
At step $j$ fix the independent seeds on the left and the ports on the right.
This fixes the input of the current call and leaves $U_{\rm seed}$ uniform.
Order the possible seeds of this call by their output times.
Given $U_{\rm seed}$, the remaining calls act monotonically, so the seeds finishing the block at or below the threshold form a prefix of this order.
For any fixed prefix the mean absolute difference between its uniform mass and its probability under the walk from $U_{\rm seed}$ is at most
$32^{-t_{\rm mix}}\le P^{-300}$ by the spectral bound applied to its centered indicator and Cauchy--Schwarz.
To allow a prefix depending on $U_{\rm seed}$, retain every $\max\{1,\lfloor\delta 2^{d_{\rm seed}}/2\rfloor\}$th prefix and both endpoints.
Every omitted prefix lies between two retained ones differing in mass by at most $\delta/2$.
Thus the expected error per call is at most $\delta/2+O(P^{-300}/\delta)\le\delta$.

Next fix $U_{\rm seed}$.
For each step and scan state, group clock values by $\lfloor v/\delta\rfloor$, where $v$ is the probability of finishing above the threshold under independent remaining symbols.
These classes are consecutive since the scan ignores the clock.
After every step round the clock down to the first value of its class in one program and up to the last in another.
Their final clocks bracket the actual clock on every row.
They use at most $2^{4g}(1+1/\delta)<P^{500}$ states per layer.
Under independent symbols the next $v$ before rounding has conditional mean equal to the current $v$, and rounding changes it by at most $\delta$.
The final $v$ is the threshold indicator, so each program has error at most $W\delta$.
The advice guarantee for both programs proves the comparison, even though their transitions can depend on the advice.

We now prove by induction that for every input the corrected clock is stochastically no later than the generated clock.
The two processes agree at terminals.
At an internal block, fix the branch choices and defer the correction at this block.
Replace its corrected calls from right to left by independent generated calls.
Each replacement can only increase upper tails since the suffix already consists of monotone generated calls.
Averaging over the branches and using the block comparison then costs $O(W\delta)<\eta$.
The local correction subtracts $\eta$ from every upper tail at or above the input, down to zero, proving the induction.
The only clock value above $T$ is $\infty$.
Thus the corrected traversal fails no more often than the unadjusted generated string.
\end{proof}

\subsection{Time spent in a subtree}\label{sec17}

Fix a good $k$ and use the corrected reference traversal.
All laws at a node $I$ are conditional on its being visited.
Let $E_I$ and $R_I$ be the laws of the clock on entry and on exit, including any correction at $I$ but before any ancestor correction.
For an internal node,
\begin{equation}\label{eq08}
 E_{I0}=E_I,\qquad E_{I1}=(1-2\beta)E_I+2\beta R_{I0},
 \qquad \left\|R_I-\tfrac12(R_{I0}+R_{I1})\right\|_1\le2\eta.
\end{equation}
Indeed, the branch choice is independent of the input.
Conditional on visiting the right child, we first visit the left with probability $2\beta$.
The left traversal has the same law whether or not the right one follows.
Each child is last with probability $1/2$, and a local mark changes at most $\eta$ mass.

\paragraph{Records that survive.}
A mark cancels all the reading inside its subtree.
After the traversal, set both endpoints of a node to $\infty$ if it is covered by a mark at itself or an ancestor, or if it is truncated.
Write $E'_I,R'_I$ for the resulting laws and $\varepsilon_I$ for the conditional probability of such a cancellation or truncation.
Then
\[
 \|E'_I-E_I\|_1+\|R'_I-R_I\|_1\le4\varepsilon_I,
 \qquad
 \sum_I\mu_I\varepsilon_I
 \le(d_*+1)^2\sqrt{2\eta}+2^{-10P}.
\]
For the second bound fix a visited ancestor $A$ and a depth below or at $A$.
The sum of the visited descendant budgets at this depth has second moment at most $2s_A^2$.
Indeed, in the unbounded process, including any earlier terminal outputs in the sum gives the conditional expectation of the final number of outputs below $A$, given only the branch choices strictly above that depth.
Apply Jensen's inequality and the geometric second moment.
Cauchy--Schwarz bounds the expectation of this sum times the mark indicator at $A$ by $\sqrt{2\eta}s_A$.
By~\eqref{eq07} its contribution to the displayed sum is at most $\sqrt{2\eta}\mu_A$.
Sum over both depths, using total prefix mass at most one per depth, and add the truncated mass.

For a position $x$, condition at its terminal prefix on the independent suffix giving $x$.
Write $E'_x,R'_x$ for the resulting endpoint laws.
At a truncation both endpoints are $\infty$.
Define
\[
 F_k(x,t)=J_0^{-1}R'_x(t),\qquad
 Z_I=\mathbb E_{x\mid I}R'_x,
\]
where the average is uniform over extensions of $I$.
Thus $Z_I=R'_I$ at terminals and $Z_I=(Z_{I0}+Z_{I1})/2$ at internal nodes.
By~\eqref{eq08} each local discrepancy contributes to at most $d_*+1$ ancestor levels, so
\begin{equation}\label{eq09}
 \sum_I\mu_I\|Z_I-R_I\|_1
 \le (d_*+1)\left(2\eta(d_*+1)+2\sum_I\mu_I\varepsilon_I\right)\le P^{-44}.
\end{equation}

\begin{claim}[Mass of surviving reads]\label{clm02}
For every good $k$ and all sufficiently large $P$, we have $F_k(t<\infty)\ge 1/20$.
\end{claim}

\begin{proof}
Every finite record under $F_k$ belongs to the shifted table.
By~\eqref{eq07} at budget one, its mass is the probability of reading that pair without cancellation divided by $S$.
Thus $S F_k(t<\infty)$ is the expected number of surviving finite reads.

The untruncated output count is geometric with mean $S$, so each value has probability at most $1/S$.
The count is therefore below $S/4$ with probability at most $1/4$.
By Claim~\ref{clm01}, with probability at least $1/2-1/4-o(1)$ the count is at least $S/4$ and the corrected traversal finishes at a finite time.
On this event every output that survives truncation and cancellation is read at a finite time.
Truncation costs $o(S)$ outputs in expectation, and cancellations cost at most $S\sum_I\mu_I\varepsilon_I=o(S)$ by~\eqref{eq07} at the terminals.
Subtracting these unconditional losses gives
\[
 S F_k(t<\infty)\ge \frac S4\left(\frac 12-\frac 14-o(1)\right)-o(S)\ge \frac S{20}.\hfill\Box
\]
\end{proof}

\paragraph{Occupancy.}
For $0\le j\le T$, put
\[
 u_I(j)=\frac S{s_I}\Pr\{\text{final entry}\le j<\text{final exit}\mid I\text{ visited}\}.
\]
The surviving child intervals concatenate to give the parent's interval, with cancelled intervals empty.
By~\eqref{eq07} and the definition,
\[
 u_I=\tfrac12(u_{I0}+u_{I1}),\qquad
 u_I(t)-u_I(t-1)=\frac S{s_I}\big(E'_I(t)-R'_I(t)\big).
\]
In particular $u_I(0)=0$, $u_I\le S/s_I$ and its total variation is at most $2S/s_I$.
Define $u_x$ at a terminal by conditioning on the suffix as above, so $u_I=\mathbb E_{x\mid I}u_x$.
A surviving read at time $t$ occupies the preceding instant, whence
\[
 S R'_x(t)\le u_x(t-1),\qquad S Z_I(t)\le u_I(t-1)\qquad(1\le t\le T).
\]

\subsection{Entropy and the size of the table}\label{sec19}

Put $B_{\rm tab}=|\mcA|/J_0$.
If $B_{\rm tab}\ge S$, the desired bound follows from $S>s/6$.
Give each shifted table entry weight one and each pair $(x,\infty)$ weight $S$.
Normalize to a law $U$.
Write $D$ for relative entropy with natural logarithms and use an overline for the uniform average over good $k$.

\begin{claim}[Relative entropy bound]\label{clm03}
Suppose $B_{\rm tab}<S$.
For every sufficiently small fixed $\beta=2^{-b}$ and all sufficiently large $P$ depending on $\beta$,
\[
 \overline{D(F_k\Vert U)}=O_\beta(1).
\]
\end{claim}

\begin{proof}
Fix a good $k$.
We bound the divergence by the information that the reading time reveals about successive branches.
At each branch we need only the time to a precision determined by its budget.

\paragraph{A potential for the reading time.}
Let $\Phi(v)=(1+v)\ln(1+v)-v$ and write
\[
 \Lambda(v,w)=\int_0^1\ln(1+(1-z)v+zw)\,dz,\qquad
 Q_I=\sum_{t=1}^T Z_I(t)\Lambda(u_I(t-1),u_I(t)).
\]
Thus $(w-v)\Lambda(v,w)=\Phi(w)-\Phi(v)$.
Define $Q_x$ in the same way with $R'_x,u_x$.
Since $\Lambda(v,w)\ge\ln(1+v)-1$ and $S R'_x(t)\le u_x(t-1)$,
\[
 D(F_k\Vert U)\le \ln(1+B_{\rm tab}/S)+1+\mathbb E_x Q_x.
\]
Here the remaining term from $\infty$ is the average of $R'_x(\infty)\ln R'_x(\infty)\le0$.
At a root $Q_I\le\ln2$.

For a power of two $h\le T$, write $[A]_h$ for the law obtained from a time law $A$ by grouping slots into consecutive blocks of size $h$, keeping $\infty$ separate.
Group the potential as well, replacing the terms on each block $C=(l,r]$ by
$Z_I(C)\Lambda(u_I(l),u_I(r))$.
This is exact for $h=1$.
Otherwise the error over all blocks is at most $2h(1+\ln(1+S))/s_I$.
Indeed, if $v,w$ are the minimum and maximum occupancies on $[l,r]$, the block error is at most
\[
 \frac{hw}{S}\ln\frac{1+w}{1+v}
 \le\frac hS(1+\ln(1+S))(w-v).
\]
Sum using the total variation bound.

Write $\mcH$ for entropy in nats and
$J(A,B)=\mcH((A+B)/2)-(\mcH(A)+\mcH(B))/2$.
To compare two children to their parent, abbreviate $Ii$ by $i$ in subscripts.
Suppose that for time laws $M_i$ and a common $\lambda\ge0$ we have on finite blocks
\[
 Z_i(C)=M_i(C)+e_i(C)-\lambda\big(u_i(r)-u_i(l)\big).
\]
Then the average grouped potential of the children minus that of the parent is at most
\[
 J([M_0]_h,[M_1]_h)+\tfrac12\ln(1+S)\sum_{i,C}|e_i(C)|.
\]
Indeed, substitute the identity and its average.
The last terms telescope in time to $-\lambda\Phi$ of the final occupancy, giving a nonpositive difference by convexity.
For the $M_i$ terms use joint concavity of $z\Lambda(v,w)-z\ln z$ by the log-sum inequality under the integral.
The remaining Jensen gaps of $z\ln z$ sum to $J$ after including the nonnegative gap at $\infty$.
Each error is multiplied by the difference of the child and parent $\Lambda$ values, of magnitude at most $\ln(1+S)$, before averaging.

The same calculation applies to the uniform average over suffixes at a terminal.
Use unit blocks, $\lambda=s_I/S$ and the same law $M_x=E_I$ for every suffix, so the entropy gap vanishes.
The error is $E'_x-E_I$, of average norm at most $2\varepsilon_I$ since the suffix was independent of entry.

At an internal node choose $\theta=\sqrt\beta$, $\lambda=(1-\theta)\rho s_I/S$ and
\[
 M_i=R_i+\frac{\lambda S}{s_i}(E_i-R_i).
\]
These are convex combinations.
By the occupancy identity the error norm for child $i$ is at most $\|Z_i-R_i\|_1+4\varepsilon_i$.
Use the block size
\[
 h_I=2^{\max\{0,\lfloor\log_2 s_I\rfloor-\lceil 24\log_2 P\rceil\}} .
\]
If $h_I>1$, then $h_I/s_i\le P^{-24}/\rho$.
The sum of prefix masses is at most $d_*+1$ and $\ln(1+S)=O(P)$.
Thus the grouping errors and the errors in~\eqref{eq09} and the cancellation estimate cost $o(1)$ in total.
Summing the comparisons from the roots to the positions gives
\[
 D(F_k\Vert U)\le O(1)+\sum_I\mu_I J([M_0]_{h_I},[M_1]_{h_I}),
\]
where here and below the sum runs over internal nodes.

\paragraph{Information at a fork.}
We show that the coefficient of the information about the two exits can be made arbitrarily small.
For time laws define
\[
 \chi(A,B)=\sum_t\frac{(A(t)-B(t))^2}{A(t)+B(t)},\qquad
 \tfrac14\chi(A,B)\le J(A,B)\le\tfrac12\chi(A,B).
\]
Zero denominators contribute zero.
For $z=A(t)/(A(t)+B(t))$ the contribution to $J$ equals $(A(t)+B(t))/2$ times the middle expression below,
\[
 2(z-1/2)^2\le z\ln(2z)+(1-z)\ln(2(1-z))\le4(z-1/2)^2.
\]
The lower bound follows by convexity after subtracting the quadratic, the upper bound by $\ln x\le x-1$.
By Cauchy--Schwarz $\chi$ is jointly convex and cannot increase under grouping.
Its summand has partial derivatives bounded in absolute value by three, so changing either law costs at most three times its $\ell_1$ change.

Work at any one time resolution, suppressing the grouping.
Put $X_I=\chi(E_I,R_I)$, $C_I=\chi(R_0,R_1)$ and $\bar R=(R_0+R_1)/2$.
By~\eqref{eq08}, $\chi(E_I,\bar R)=X_I+O(\eta)$.
We claim, with absolute constants,
\begin{equation}\label{eq10}
 \begin{aligned}
 J(M_0,M_1)&\le O(\theta) C_I+O(\beta^2/\theta)(X_I+\eta),\\
 (X_{I0}+X_{I1})/2&\le(1-\beta/4)X_I+O(C_I+\eta).
 \end{aligned}
\end{equation}
For the first inequality, $2\beta\rho=1-\rho$ gives
\[
 \begin{aligned}
 (M_0+M_1)/2&=(1-\theta)\rho E_I+(1-(1-\theta)\rho)\bar R,\\
 M_0-M_1&=\theta(R_0-R_1)+2(1-\theta)(1-\rho)(E_I-\bar R).
 \end{aligned}
\]
The average dominates $\theta(E_I+\bar R)$ for sufficiently small $\beta$.
Use the upper bound on $J$ and square the two terms separately, paying a factor of two.

For the second inequality, convexity and the right entry law in~\eqref{eq08} give
\[
 \tfrac12(X_{I0}+X_{I1})
 \le \tfrac12\sum_{i=0}^1\chi(E_I,R_i)-\beta\chi(E_I,R_1)+\beta C_I.
\]
For $f_u(x)=(u-x)^2/(u+x)$ and $v=(x+y)/2$,
\[
 \frac{f_u(x)+f_u(y)}2-f_u(v)
 =\frac{u^2(x-y)^2}{(u+x)(u+y)(u+v)}
 \le 2\frac{(x-y)^2}{x+y},
 \qquad f_u(v)\le4f_u(y)+\frac{(x-y)^2}{x+y}.
\]
For the last bound write $u-v=(u-y)+(y-x)/2$ and use $u+v\ge (u+y)/2$ and $u+v\ge v$.
After summing over times the first inequality bounds the average by $\chi(E_I,\bar R)+2C_I$.
The second gives $\chi(E_I,R_1)\ge (\chi(E_I,\bar R)-C_I)/4$, proving~\eqref{eq10}.

To sum the contraction while changing time resolution, write $X_I(h),C_I(h)$ for the grouped quantities.
Let $d_1=\lceil100\beta^{-1}\ln P\rceil$ and
\[
 h_I^{(d)}=\max\{1,2^{-d}h_I\},\qquad
 h_I^-=h_I^{(d_1)},\qquad Y_d=\sum_I\mu_I X_I(h_I^{(d)}).
\]
Each child has $h_{Ii}^{(d)}\ge h_I^{(d+1)}$ since $\rho\ge1/2$.
Refine both children to the latter resolution and apply~\eqref{eq10}.
Counting roots separately using $\chi\le2$, for $0\le d<d_1$ we get
\[
 Y_d\le 2+(1-\beta/4)Y_{d+1}
        +O\left(\sum_I\mu_I C_I(h_I^-)+d_*\eta\right).
\]
The tail is at most $2(d_*+1)e^{-\beta d_1/4}=o(1)$.
Summing the geometric series costs at most $4/\beta$.
Substitute the resulting bound on $Y_0$ in the first line of~\eqref{eq10}.
We may replace $R_i$ by $Z_i$ in the sum of $C_I(h_I^-)$ at cost $o(1)$ by~\eqref{eq09} and the Lipschitz bound.
Using $\chi\le4J$ and $\theta=\sqrt\beta$ gives, for an absolute $C$,
\begin{equation}\label{eq11}
 D(F_k\Vert U)\le O_\beta(1)+C\sqrt\beta\sum_I\mu_I J([Z_0]_{h_I^-},[Z_1]_{h_I^-}).
\end{equation}

\paragraph{How much timing information is needed?}
First consider a coarser observation with block size
$h_I^+=\min\{T,2^{\lfloor\log_2s_I\rfloor+\lceil24\log_2P\rceil}\}$.
We claim that
\[
 \sum_I\mu_I J([Z_0]_{h_I^+},[Z_1]_{h_I^+})\le\ln2+o(1).
\]
Under $F_k$, given prefix $I$, the next bit is fair and the two conditional time laws are $Z_0,Z_1$.
Thus $J$ is the information the block reveals about this bit.
Terms with $h_I^+=T$ together cost at most the entropy of the finiteness indicator, at most $\ln2$, by the chain rule applied to the indicator of a finite time.

Group the other nodes by depth and budget, giving $O_\beta(P^2)$ groups.
In one group write $h=h_I^+<T$.
Along a traversal the surviving child intervals at that depth are disjoint.
At most $T/h$ have endpoints in different blocks, since each crosses a boundary, including the final boundary before $\infty$.
By~\eqref{eq07},
\[
 \sum_{I\text{ in group}}\sum_{i=0}^1\mu_{Ii}
 \|[E'_i]_h-[R'_i]_h\|_1\le 2(s_I/S)T/h=O(P^{-23}).
\]
Here $s_I$ is common to the group.
Use the cancellation estimate to remove the primes.
Now $R_0-R_1=(1-2\beta)(R_0-E_0)+(E_1-R_1)$ by~\eqref{eq08}.
Replacing $R_i$ by $Z_i$ using~\eqref{eq09} and applying $J(A,B)\le\|A-B\|_1$ proves the claim.

For a joint law $A$ on positions and times let $G_k(A)$ be the extra information about the next position bit given by the fine block beyond the coarse block.
More precisely, sum over internal prefixes $I$, weighting by their probabilities under $A$, the mutual information between the next bit and the fine block conditional on prefix $I$ and the coarse block.
For $F_k$ this is the difference between the sum in~\eqref{eq11} and the coarse sum just bounded.

Let $U_0$ be defined as $U$ with every finite pair available.
It has uniform positions independent of time.
On the support of $U$,
\[
 \ln(U/U_0)=\ln\frac{T+S}{B_{\rm tab}+S}\le\ln(13P).
\]
We first bound $\overline{G_k(U)}$.
For finite $t$, index the bits of $t-1$ by their weights $2^j$ and reveal them in decreasing $j$.
The additional bits are precisely those with $\log_2 h_I^-\le j<\log_2 h_I^+$.
For a fixed prefix $I$ and time bit, its contribution under $U$ is independent of $k$ whenever counted, since all earlier time bits and finiteness are given.
If $I$ contains $z_I$ zeros, it is internal only for $k\le z_I<k+L$ and
\[
 \log_2s_I=(L+k-z_I)\log_2(1/\rho).
\]
The bit is counted only when this center lies in an interval of width $O_\beta(\ln P)$ around its bit index, by the definitions of $h_I^\pm$.
It occurs for at most $O_\beta(\ln P)$ choices of $k$.
Counting each prefix and bit once costs at most the mutual information between position and time, at most $D(U\Vert U_0)\le\ln(13P)$ by independence under $U_0$.
By Claim~\ref{clm01} there are at least $K/2\ge P/4$ good choices, giving
$\overline{G_k(U)}=O_\beta(\ln^2 P/P)$.

\paragraph{Transferring the bound to the traversal.}
For either resolution reveal position bits in order, revealing just enough time bits before each internal branch to know its block, starting with finiteness.
This is possible since the block sizes never increase down the tree.
Reveal any remaining bits at the end.
In either order the bits already revealed determine which bit comes next.
The resulting decision tree identifies the pair $(x,t)$ at each leaf, so the chain rule applies along either tree.
For a law $A$ supported on the table including $\infty$, sum the conditional divergences from a fair bit at the internal position branches in each order.
The fine sum minus the coarse sum is $G_k(A)$.
The relative entropy chain rule therefore gives
\[
 0\le G_k(A)\le D(A\Vert U_0)\le D(A\Vert U)+\ln(13P).
\]
For any mixture $A=\sum_j w_j A_j$ it also gives
\[
 \left|G_k(A)-\sum_jw_jG_k(A_j)\right|\le\sum_jw_jD(A_j\Vert A).
\]
Indeed, the right-hand side is the mutual information between the mixture index and $(x,t)$.
Divergence from a fair bit equals $\ln 2$ minus entropy.
Thus in either order, the average increase in the sum upon conditioning on the index is exactly the contribution of the position bits at internal branches to this mutual information.
Both increases lie between zero and the full mutual information, and the left-hand side is their absolute difference.

Write $F_k=wF_{\rm lo}+(1-w)F_{\rm hi}$ by conditioning on $F_k/U\le\sqrt P$ and its complement, omitting terms of zero weight.
Then $U$ contains $F_{\rm lo}$ with weight $c=w/\sqrt P$.
The residual component has density at most $1/(1-c)$ relative to $U$ and hence weighted divergence at most $-(1-c)\ln(1-c)\le c$.
The mixture bound and nonnegativity give
\[
 wG_k(F_{\rm lo})\le\sqrt P\,G_k(U)+wD(F_{\rm lo}\Vert U)+w.
\]
For $F_{\rm hi}$ we have $D(F_{\rm hi}\Vert U)\ge\tfrac12\ln P$, so $G_k(F_{\rm hi})\le3D(F_{\rm hi}\Vert U)+\ln13$.
For the split of $F_k$ the mixture bound costs at most $\ln2$, and the weighted component divergences from $U$ sum to at most $D(F_k\Vert U)+\ln2$.
Thus
\[
 \overline{G_k(F_k)}\le\sqrt P\,\overline{G_k(U)}
      +3\overline{D(F_k\Vert U)}+O(1)
 \le 3\overline{D(F_k\Vert U)}+O(1).
\]
Combining the coarse bound with~\eqref{eq11} and averaging gives
\[
 \overline{D(F_k\Vert U)}\le O_\beta(1)+3C\sqrt\beta\,\overline{D(F_k\Vert U)}.
\]
Since $C$ is absolute, we can fix $\beta$ so small that $3C\sqrt\beta<1/2$ and absorb the last term.
\end{proof}

\begin{proof}[Proof of Lemma~\ref{lem03}]
It remains to consider $B_{\rm tab}<S$.
Under $U$, the event $t<\infty$ has probability $B_{\rm tab}/(B_{\rm tab}+S)$.
By Claim~\ref{clm02}, this probability is at least $1/20$ under $F_k$ for every good $k$.
Projecting onto this event and bounding the binary entropy by $\ln 2$ gives
\[
 D(F_k\Vert U)\ge \frac 1{20}\ln\frac{B_{\rm tab}+S}{B_{\rm tab}}-\ln 2.
\]
Averaging and applying Claim~\ref{clm03} yields $B_{\rm tab}=\Omega(S)=\Omega(s)$.
Thus $|\mcA|\ge c_{\rm p}J_0s$ for a sufficiently small positive rational constant $c_{\rm p}$.
\end{proof}

\end{document}